# Title: **A DNA rhapsody on data storage and processing**

**Author: Peter R. Cook[1]***

**Affiliations:**

[1]The Sir William Dunn School of Pathology, University of Oxford; Oxford OX1 3RE, UK.

*Corresponding author. Email: peter.cook@path.ox.ac.uk

**Abstract:** I compare information processing in DNA and computers. The potential coding capacity of our reference genome is arguably beyond the limit of everyday comprehension (just one of $\sim 10^{1.8 \text{ billion}}$ possible sequences). DNA can store a thousand more bytes/gram than silicon using a billionth of the energy, some DNA frozen ~2 M y ago is so stable it still encodes an entire ecosystem, and our germline mutation rate is only $\sim 10^{-8}$/nucleotide/generation. Silicon’s edges are data-transfer speed and programming ease. I argue DNA encodes three types of information: the linear base sequence specifies RNA sequence, spontaneous self-assembly into three-dimensional clusters (called transcription factories and condensates) generates nano-wired computers determining cell fate, and our brains exploit these computers as we remember and forget.

## Introduction

I compare ways our DNA stores and processes data with the ways our computers work, a tradition established by von Neuman (*1–3*). I begin with properties of DNA and silicon chips, before describing how DNA determines cell fate, as well as brain structure and memory processing. I will not discuss burgeoning uses of DNA *in vitro* for computation (*4, 5*), or nanomachine construction and operation (*6, 7*).

## DNA versus silicon chips as memory devices

A DNA molecule in a mid-length human chromosome of ~100 Mbp is ~2 nm wide with a contour length of ~34 mm. Grasping such length-to-width ratios is difficult when nothing in the everyday world is like it. An analogy brings this home: a kite string with a diameter of 2 mm is a million times wider, and if it had the same length-to-width ratio, it would be 34 km long. Perhaps more incredibly, all the unmagnified DNA in the 46 chromosomes in one of our cells is so flexible it can be scrunched up into a nucleus only ~10 µm wide. Note that the threshold above which DNA starts to bend *in vitro* (the persistence length) is ~50 nm (*8*), and that our chromosomes are not particularly long – as 18 of the 19 in the South American lungfish are each longer than all of ours put together (*9*).

The potential coding capacity of DNA is even further beyond everyday comprehension. The reference sequence of the human genome is a string of >3 billion bases (A, C, G, or T). As the number of possible sequences of length $L$ is $4^L$, when $L$ = 1, 2, 3, and 200, there are 4, 16, 64, and $1.6 \text{ x } 10^{120}$ possible combinations; contrast the last figure with the $\sim 10^{80}$ atoms in the known universe (*10*). Consequently, the complete reference sequence is just one of an unimaginably large number (i.e., $\sim 10^{1.8 \text{ billion}}$), which I suggest should have a name: a ‘hugol’ – a portmanteau of *hu*man *g*enome and ‘goog*ol*’, with the latter being a measly $10^{100}$.

I now compare some properties of DNA with those of 3D NAND flash memory – chosen because it is ever-present in our micro-SD cards and mobile phones (*11, 12*). A canonical base pair contains ~130 atoms (excluding those in water, bound ions, proteins; *13*), and a memory cell in a 3D NAND roughly $10^6$–$10^7$ (**Fig. 1A**; calculated assuming volumes of individual cells are filled with silicon). Importantly, base pairing (A-T, G-C) provides redundancy. Consequently, DNA was used years ago to store and retrieve digital data, including a book with >50,000 words (plus 11 images), and ~200 MB in 35 files (*4, 14, 15*). With a theoretical data density of ~17.5 exabytes/g (**Fig. 1A;** *15*), just 10 kg DNA could store $\sim 1.75\text{x}10^{23}$ bytes – an amount projected to be required by the whole world in 2050 (*16, 17*). The ‘Bekenstein bound’ sets an absolute limit for the amount of information that can be contained in a given volume. For a system of energy $E$ in a sphere of radius $R$, the maximum entropy is $\leq (2\pi k_B ER)/(\hbar c)$, where $k_B$ is Boltzmann’s constant, $\hbar$ the reduced Planck constant, and $c$ the speed of light. For 1 kg in 1 *L*, this corresponds to $\sim 10^{31}$ bits and a maximum of $\sim 10^{51}$ operations/s at the Margolus-Levitin limit (*18*).

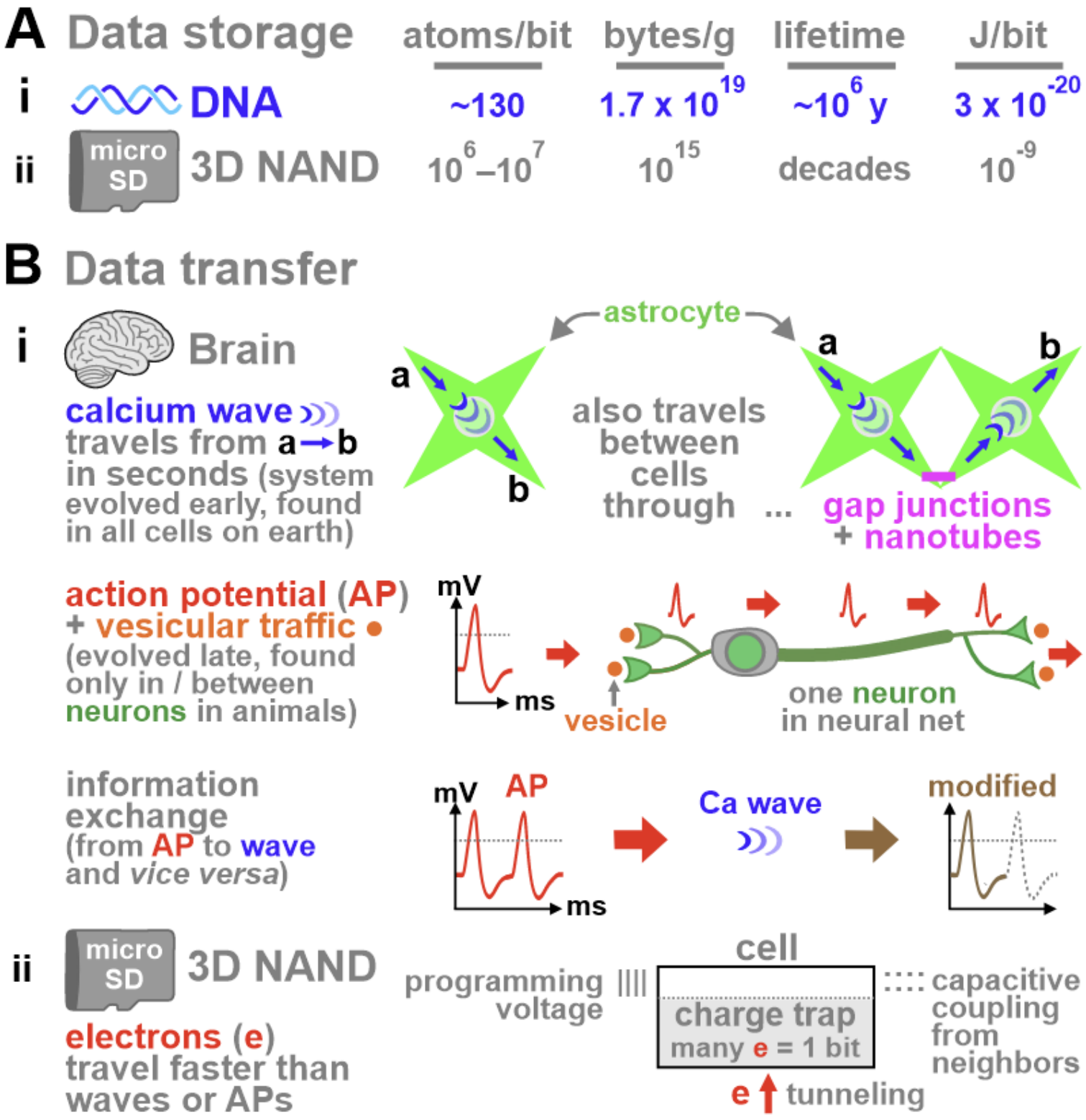

**Fig. 1**. Data storage and transfer in DNA, 3D NANDs, and brain cells. (**A**) Broad-brush figures for storage where (i) DNA out-performs (ii) 3D NANDs. (**B**) Data transfer. (i) Brains (specified by DNA). Top: $Ca^{2+}$ waves transmit information (from a to b) through individual astrocytes (left) and neurons (not shown) at tens of μm/s, and between cells (right) through gap junctions, nanotubes, and extracellular ATP signals (latter not shown). Middle: action potentials travel at m/s through neurons, and between neurons via vesicular traffic (at μm/s). Bottom: data in action potentials and waves can be exchanged bidirectionally, with action potentials modifying waves, and *vice versa* (here, one spike is lost, but wave passage through a reaction-diffusion system can amplify waves and add spikes). (ii) Faster transfer in 3D NANDs, where electrons (e) tunnel through oxide layers into charge traps (ns–μs tunneling/bit), with entry regulated by programming voltages plus capacitive coupling with neighboring cells.

A short DNA strand with a specified sequence can be made (‘written’) at 0.5–1 base/s using classical phosphoramidite chemistry (*19*), and an emerging enzymatic approach can synthesize (at ~1 base/s) $\sim 5.3 \times 10^{11}$ sequences/$cm^2$ on a solid surface (*20*). Moreover, platforms like Illumina’s NovaSeq ‘read’ $10^{9}–10^{10}$ bases/h. Therefore, vast amounts of data are already being written into, and read from, DNA daily – with speeds increasing rapidly.

How stably can DNA store data? The answer is: extraordinarily well. For example, DNA (deposited ~2 M years ago) has been recovered from permafrost in Greenland, and sequencing shows it encoded an ecosystem containing birches, poplars, mastodons, reindeer, and geese (**Fig. 1A**; *21*). Incredibly, the germline mutation rate in man is $\sim 1–1.5 \times 10^{-8}$ per nucleotide per generation (*22*). This means that many of our core genes encode short base sequences unchanged since LUCA, the last universal common ancestor of all bacteria, archaea, and metazoans (*23*) – who lived $\sim 3.5 \times 10^{9}$ y ago ($\sim 10^{12}$ generations, assuming 1 d/generation). In comparison, 3D NANDs store data for decades at best, with retention time being limited by wear, temperature, and operating condition (**Fig. 1A**; *11, 24*). The exceptional stability of DNA underpins the speculative panspermia model which posits that DNA originally arrived on earth from outer space, although many think this unlikely given radiation levels (*25*).

What energy costs are associated with computation? Any irreversible step like erasing a bit has an energy cost. At the ‘Landauer limit’ this is $k_BT\log_2$ (where $T$ is absolute temperature) – which gives $\sim 2.87 \times 10^{-21}$ J/bit at room temperature (*18*). Stopped-flow calorimetry shows that DNA polymerase releases -9.8 to -16 kcal/mol for every base added *in vitro* (*26*) – equivalent to $\sim 3 \times 10^{-20}$ J/bit, assuming each base encodes 2 bits (**Fig. 1A**). DNA synthesis using phosphoramidite chemistry uses more energy than this thermodynamic minimum due to costs of deprotection, solvents, wash cycles, etc. (*27*). 3D NANDs use $\sim 10^{-9}$ J/bit when processing data (calculated assuming a 16 kb page with 1.3 x $10^5$ bits is read using 15–20 V and 5–10 mA in 200–800 µs; *28*).

Now compare the speed of data transfer in single cells in our brains (where DNA specifies infrastructures) with that into memory cells in a 3D NAND. Shannon’s theorem sets the maximum rate of reliable information transmission, $C$, as $B\log_2(1+S/N)$ bits/s, where $B$ is bandwidth and $S/N$ is signal-to-noise ratio (*18, 29*). This example will arguably be the only case where silicon out-performs DNA. As background, I first summarize how electrical signals are transmitted in cells, beginning with calcium ($Ca^{2+}$) signaling found in all organisms from bacteria to man (**Fig. 1Bi,** top; *30*). Here, information travels as $Ca^{2+}$ waves across cells at 10–100 µm/s through diffusion and regenerative release from intracellular stores, as propagation is sustained by active channels and pumps. Such channels and pumps are understood to be present, and are not shown in my cartoons. Waves also travel between cells through gap junctions, nanotubes, and via extra-cellular ATP signaling (*30–32*). A faster system found in animal neurons evolved later (**Fig. 1Bi**, middle; *33*): action potentials travel at 0.5–20 m/s in non-myelinated neurons, and 10–100 m/s in myelinated ones, through regenerative activation of voltage-gated sodium channels to produce digital spike trains. As before, channels and pumps are not shown. Action-potential behaviour emerges only within a narrow ‘Goldilocks zone’ of parameters called the locally-active edge-of-chaos regime (*34*). Significantly, data flows from input to output synapses in granule cells (the main neuron in our cerebella) must pass nuclei. Data also travels between synapses in different neurons at $10^2$–$10^3$ bits/s (*29*) via vesicles that dock and fuse in milliseconds (*35*). The $Ca^{2+}$ system acting in non-neuronal cells like astrocytes is usually seen as supporting the sodium-based one (*36*), as the two are tightly coupled both physically (e.g., cytoplasmic ‘veils’ of one protoplasmic astrocyte embrace ~5 granule-cell soma) and electrically (as action potentials modify $Ca^{2+}$ waves, and *vice versa*; **Fig. Bi**, bottom; *37–42*). Data transfer in 3D NANDs is faster: it depends on (Fowler-Nordheim) electron tunneling through an insulating oxide layer into a charge trap (**Fig, 1Bii**), with the fastest operation (read latency) taking 50–100 µs, and the slowest (erase latency) 2–5 ms (*11*).

I now compare speeds in many neurons versus many cells in 3D NANDs. It turns out there are large difference between speeds in our peripheral sensors and brains (*43*). For example, each cone in an eye converts a varying light input into a membrane voltage (output ~270 bits/s), with ~6x$10^6$ cones/eye producing ~1.6x$10^9$ bits/s. This raw output is highly compressed as it passes to the center where data processing for complex tasks (like reading, speaking, solving Rubik’s cube) occurs at just ~10 bits/s. Note that most sodium-based signaling between central neurons also occurs at ~10 bits/s, with our ‘brain waves’ varying from slow delta ones (0.5–4 Hz, associated with sleep and memory consolidation), through theta (4–8 Hz – memory, creativity, relaxation), alpha (8–12 Hz – calm, focus, learning), beta (13–30 – active thinking), to fast gamma waves (30–200 Hz – sensory processing, attention; *44, 45*). All these transfers are much slower than those in 3D NANDs, where page-program times are hundreds of µs for thousands of cells in parallel (*11*).

Next, compare energy use by brains and large language models (LLMs) that rely primarily on high-bandwidth but volatile memory (HBM/DRAM) rather than 3D NANDs. Our brains consume ~20 W (~72 kJ/h) for all their tasks, and roughly ten-fold more energy per gram than most other tissues (*46, 47*). Order-of-magnitude estimates suggest that one hour of inference by a modern LLM consumes a comparable amount of energy (tens to hundreds of kJ/h, with exact values depending on hardware and workload; *48, 49*). These figures do not include energy used during training. It is difficult to establish what brains require for this (energy passing through the system per unit time per unit mass could be useful here; *46*). In contrast, training GPT-4 over weeks consumes vast amounts, reaching $\sim 10^{10}$–$10^{11}$ J for the billions of tokens involved (*18*). As deployment scales and agentic consumers proliferate, recent projections point to inference energy already exceeding training energy, with hundreds of tokens (and so slightly fewer words) now being delivered daily when averaged over every person on our planet (*50*).

From a physical perspective, the Bekenstein bound constrains absolute information content, the Landauer limit sets the minimum energy cost per bit operation, and Shannon’s capacity defines the maximum reliable information rate of a channel. Within these constraints, DNA emerges as a denser, longer-lived, and more energy-efficient storage medium and data processor than our best silicon chips. Silicon’s advantages are data-transfer speed and programming ease. Both operate in regimes far from physical limits, leaving substantial room for improvement and development of alternative media.

## DNA as a nano-wired data processor

Sequence information in chromosomes of fibroblasts and neuroblasts is identical, but it is processed differently to generate major parts of skin and brain. Different concentrations of transcription factors are key determinants (allied to inputs from within cells, surrounding cells, and the environment). These factors bind to – and promote – copying (transcription) of different DNA segments into RNAs that specify different proteins found in different tissues. These copying circuits are so stable that whenever I accidentally cut my finger, fibroblasts (and other relevant cells) always regrow (never neuroblasts or irrelevant cells). Clearly, chromosomes constitute nano-wired computers able to specify cell and tissue type stably for decades. Unfortunately, we still have a sketchy understanding of how this is achieved (*51–53*).

The traditional explanation of how cell fate is determined begins with different transcription factors being present in different progenitor cells. Then, factors diffuse to, and bind to, particular genic and non-genic transcription units wherever they might be in 3D nuclear space; next, binding promotes initiation by RNA polymerase and synthesis of a messenger RNA (mRNA) that encodes a protein, or a regulatory enhancer RNA (eRNA; *54*). In man, eRNAs outnumber mRNAs by ~10:1 (*55*). A particular fate is specified by a particular set of eRNAs and mRNAs (*56*), with stability being maintained in two general ways. First, lymphocyte progenitors record ‘memories’ of antigens by rearranging their DNA sequences. However, this is an exceptional case, as there is no evidence for sequence changes as cells like fibroblasts and neuroblasts differentiate. Second, stable biochemical circuits ensure that appropriate concentrations of critical transcription factors are maintained (*57*). A variant of this second way (encapsulated in the pan-genomic model) involves clusters of active polymerases (rather than isolated ones) making most transcripts, with clustering being central to stable expression (*53*). Such clusters are called transcription factories, condensates, and hubs (*54*, *58, 59*). I will use the general term ‘cluster’ for such aggregates, as all contain local concentrations of components that work through the law of mass action to ensure efficient RNA production (e.g., the concentration of RNA polymerase II in a factory in a mammalian cell is ~1,000-fold higher than in the surrounding nucleoplasm; *60*).

Four important forces drive clustering of active transcription units. All four depend on information in the 1D DNA sequence that specifies where proteins bind; all exploit the incredible flexibility of DNA. First, >80% eukaryotic transcription factors plus the catalytic subunit of RNA polymerase II contain intrinsically-disordered domains that spontaneously aggregate, including when bound to DNA (**Fig. 2A**; *61, 62*). Second, many factors dimerize (typical equilibrium constant $\sim 10^{-7}$ M), so ~1% are dimeric at typical cellular concentrations of ~1 nM (**Fig. 2Bi**). If DNA is present containing two cognate binding sites 10 kb apart, ~67% are dimeric. This increase results from factors binding specifically to nearby sites so the resulting close tethering increases the chances they collide and dimerize (**Fig. 2Bii**; *63*). If dimers bind to each other, inter-dimer binding promotes cluster growth. The third force acts on any particle of >5 nm diameter whether or not it has any affinity for another particle. For example, large 25 nm polymerases are bombarded from all sides by many 1 nm proteins filling cells, and Brownian motion ensures two polymerases may occasionally come together. Then, small particles are sterically excluded from entering the volume between the two (green zone in **Fig. 2C**). Consequently, a net force keeps the two polymerases together that is greater than forces knocking them apart – so the two tend to stay together even if they have no affinity for each other. In other words, free-energy costs of ordering two large particles are less than benefits accruing from the increased disorder of many smaller ones. If particles bind to DNA, this entropic ‘depletion attraction’ stabilizes clusters (*64*). The fourth force results from positive feedback applied to the other three. It was uncovered using simulations of ‘red’ spheres (representing polymerases/transcription factors) binding reversibly to ‘red’ promoters (genic and non-genic); red spheres spontaneously aggregate (**Fig. 2D**; *65, 66*). This emergent process requires bi-/multi-valency, so complexes can act as bridges stabilizing loops; consequently, it is called a ‘bridging-induced attraction’. Forming one bridge doubles the local concentration of promoters, which triggers positive feed-back that operates without extra energy input to recruit more polymerases/factors/promoters (up to a limit where it becomes impossible to pack in more DNA). Strikingly, simulating red and green spheres yields distinct red and green clusters. When strings representing whole human chromosomes are colored according to local activity, topologically associating domains and A/B compartments all appear without invoking additional mechanisms.

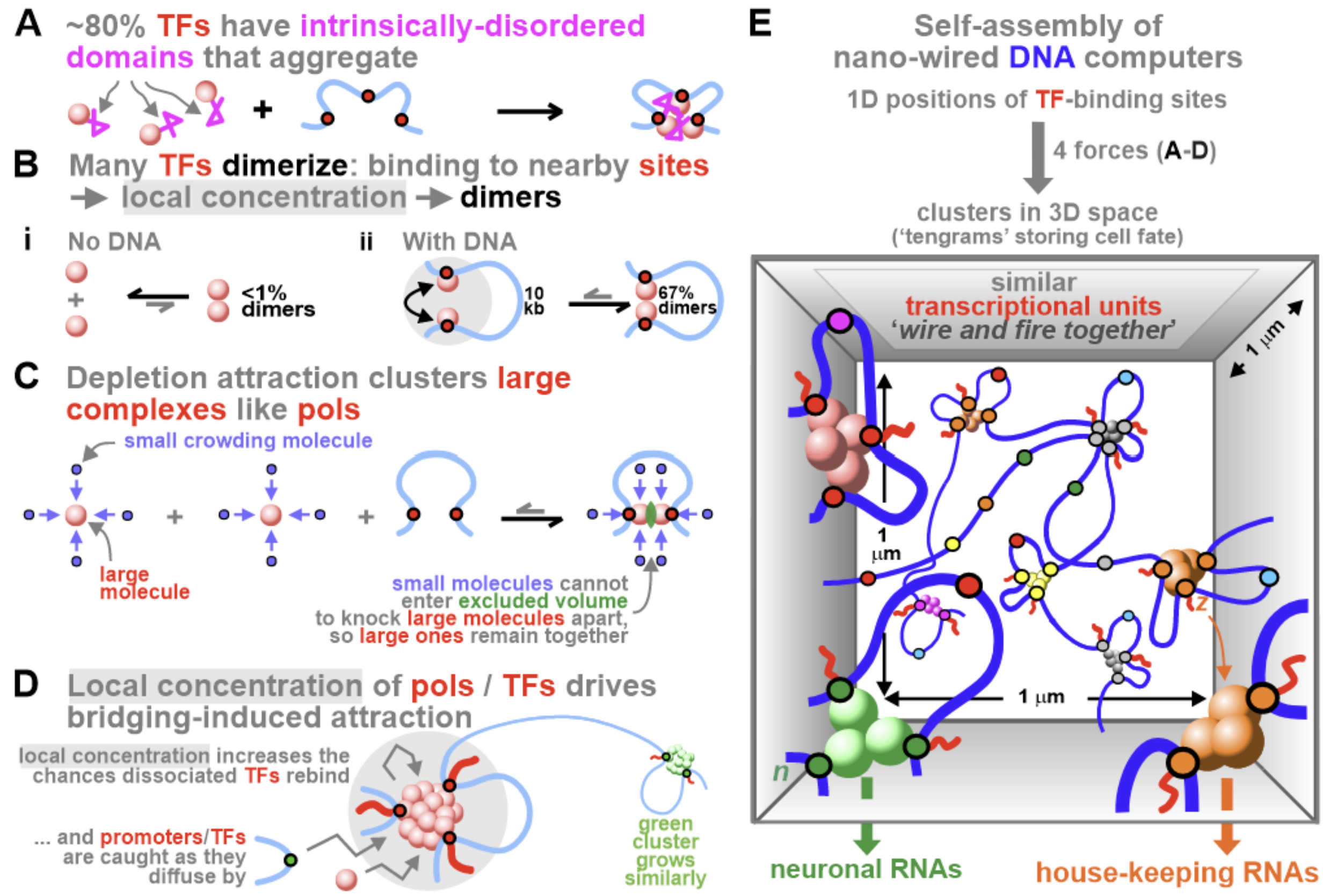

**Fig. 2. Four forces driving self-assembly of nano-wired computers specifying cell fate.** TF: transcription factor. Pol: RNA polymerase. (**A**) TFs with disordered domains bind to binding sites on DNA and co-aggregate. (**B**) Typical TFs are likely to dimerize. (**C**) The depletion attraction. (**D**) The bridging-induced attraction. (**E**) Cartoon illustrating part of the DNA computer/memory system determining cell fate in a human neuron (adapted from *112*). DNA folding ensures similarly-colored promoters (small spheres) wire and fire together in similarly-colored clusters. Here, a green cluster makes neuronal eRNAs/mRNAs while an orange one makes housekeeping RNAs. The memory trace is a transcriptional engram (‘tengram’). Cluster density ($\sim 9/\mu m^3$) is roughly correct, but only a few (shorter) loops with a few active promoters are shown for clarity (there are ~10 loops/cluster; *53*). It is unlikely the same set of clusters is found in another neuron in a clone as there are so many potentially-active promoters (compared to currently-active ones), and so many possible similarly-colored clusters. Unit *n* (bottom left) is about to fire. When transcription of *z* (bottom right) terminates, *z* might later be transcribed in a different cluster (orange arrow).

Given these 4 forces, Nature can either expend energy to stop clustering, or go with the flow – which seems likelier. Then, assembly does not rely on complex biochemical circuitry, but ultimately on positions of binding sites in the 1D sequence (**Fig. 2E**, top). Moreover, all 4 forces probably acted in LUCA as it encoded polymerases and factors like those known today (*67*). Importantly, this gave evolution plenty of time to select 1D positions facilitating self-assembly of stable differently-colored clusters – and this also seems likely given these 1D positions are so highly conserved (*68, 69*). Effects of these forces point to different clusters specializing in transcribing different sets of units (in **Fig. 2E**, green neuronal units co-fire in green clusters, while orange housekeeping units are copied into RNAs in orange clusters; *55*). Consequently, neurons and fibroblasts contain different clusters transcribing different units. Of course, epigenetic inputs and extra-cellular signals (*70*) stabilize particular clusters. This can be summarized as follows: cluster type determines fate type, with clusters carrying the physical memory trace of that fate. Such traces are called transcriptional engrams (‘tengrams’; *71*) by analogy to those of neural memories called ‘engrams’ (*72*). Critically, outputs from this computer (specific eRNAs/mRNAs) depend on continuing structural changes (e.g., in **Fig. 2E**, *z* may terminate and reattach to the orange cluster at bottom right). This contrasts with corrupted or lost outputs induced by changes in silicon-based infrastructures (*11, 24*).

Evidence for this model has been reviewed (*55, 59*), so I mention just three kinds. First, essentially all transcription should occur in clusters; it does. Thus, there are hundreds of human rRNA genes in tandem arrays on 5 chromosomes, and only some are transcribed by RNA polymerase I at any moment – and only these are clustered in nucleoli (*73, 74*). Similarly, >92% of all nascent RNAs made by polymerases II and III are found in nucleoplasmic clusters (*75*). Second, clusters of active units should yield many genomic contacts; they do. Thus, in bacteria, essentially all loops are anchored by active units (*76*). In mammals, the highest-resolution contact data available (for mouse *Klf1* + *Ppm1g* loci) show that >67% contacts involve active units making eRNAs/mRNAs (*77*). Third, related units should be co-transcribed in clusters rich in appropriate factors; they are. For example, gene sets regulated by ERα, or KLF1, or NFκB, or TFEC, are each only active when co-clustered (*78–81*).

Importantly, clustering increases system stability and noise resistance. In chemistry, conversion of one stable compound into another requires an activation energy greater than the energy barrier between the two (**Fig. 3A)**. In biology, Waddington imagined that stem cells differentiated by rolling through an energy landscape to end up in ever-deeper valleys (**Fig. 3Bi**; *82*). Then, inevitable noise in the system acts as a ‘speed bump’ (*83*) that inadvertently diverts a cell down the wrong path (in **Fig. 3Bi**, from a fibroblast to a myoblast). Obviously, cell fates are more stable if valleys are deeper. As active units cluster, clusters must be in deeper free-energy minima (**Fig. 3Bii;** *53*).

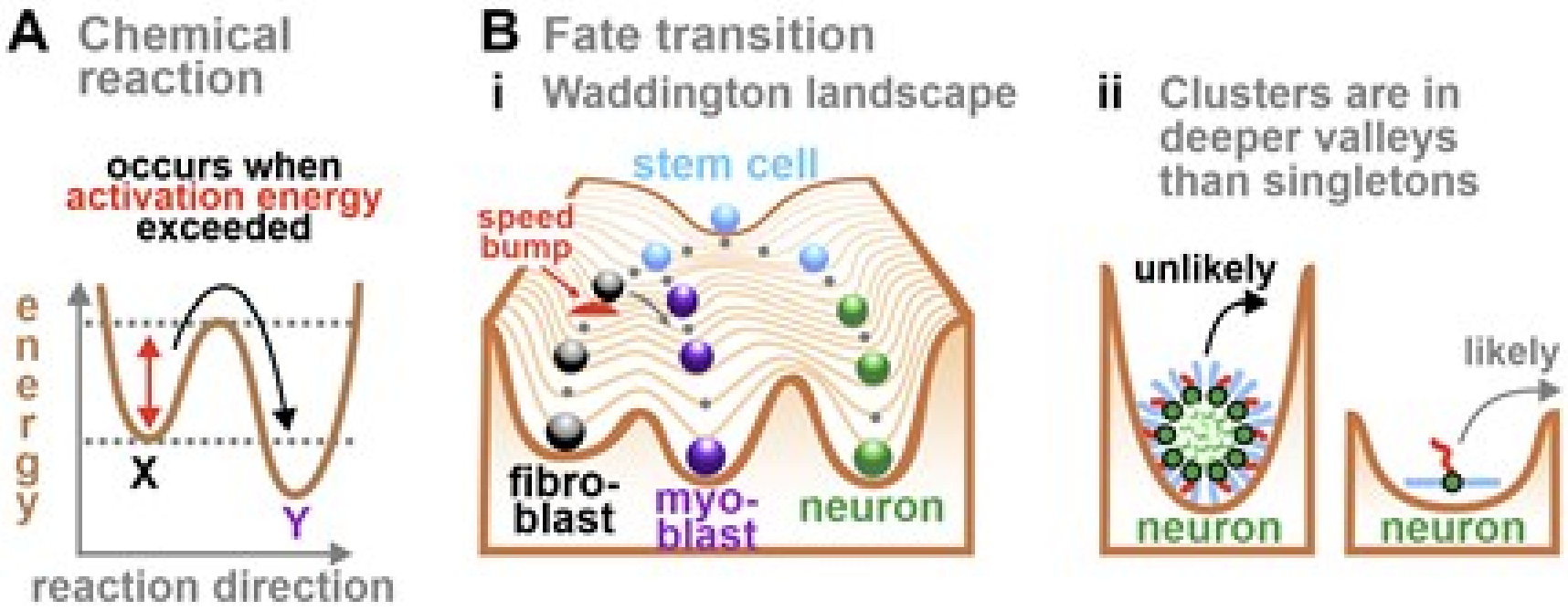

**Fig. 3. Stabilities of chemical reactants and cell fates.** (**A**) Chemical reaction. X is converted to Y only if sufficient activation energy enables travel over the hill (black arrow). (**B**) Fate transition. Iconography adapted from (*53, 82, 83*). (i) Waddington landscape. A stem cell (blue ball) differentiates as it rolls through the landscape (peak height indicates potential energy). Noise (red speed bump) might divert a cell down the wrong path (grey arrow). (ii) Clusters of transcription units are in deeper valleys than singletons, so clustering stabilizes cell fate.

## DNA specifies brain structure and function

How DNA specifies brain structure and function remains ‘*a riddle wrapped in a mystery inside an enigma*’ (adapted from Winston Churchill’s broadcast about Russia; *84*). In the ‘standard’ model for the way our brains work, memory traces (‘engrams’) are stored in ‘strengthened’ synapses (*72*). This idea is captured by the phrase ‘*cells that fire together, wire together*’ (*85*). Put simply, our neural circuits compute using synaptic weights embedded in complex neuronal connectomes (**Fig. 4A**; *86, 87*).

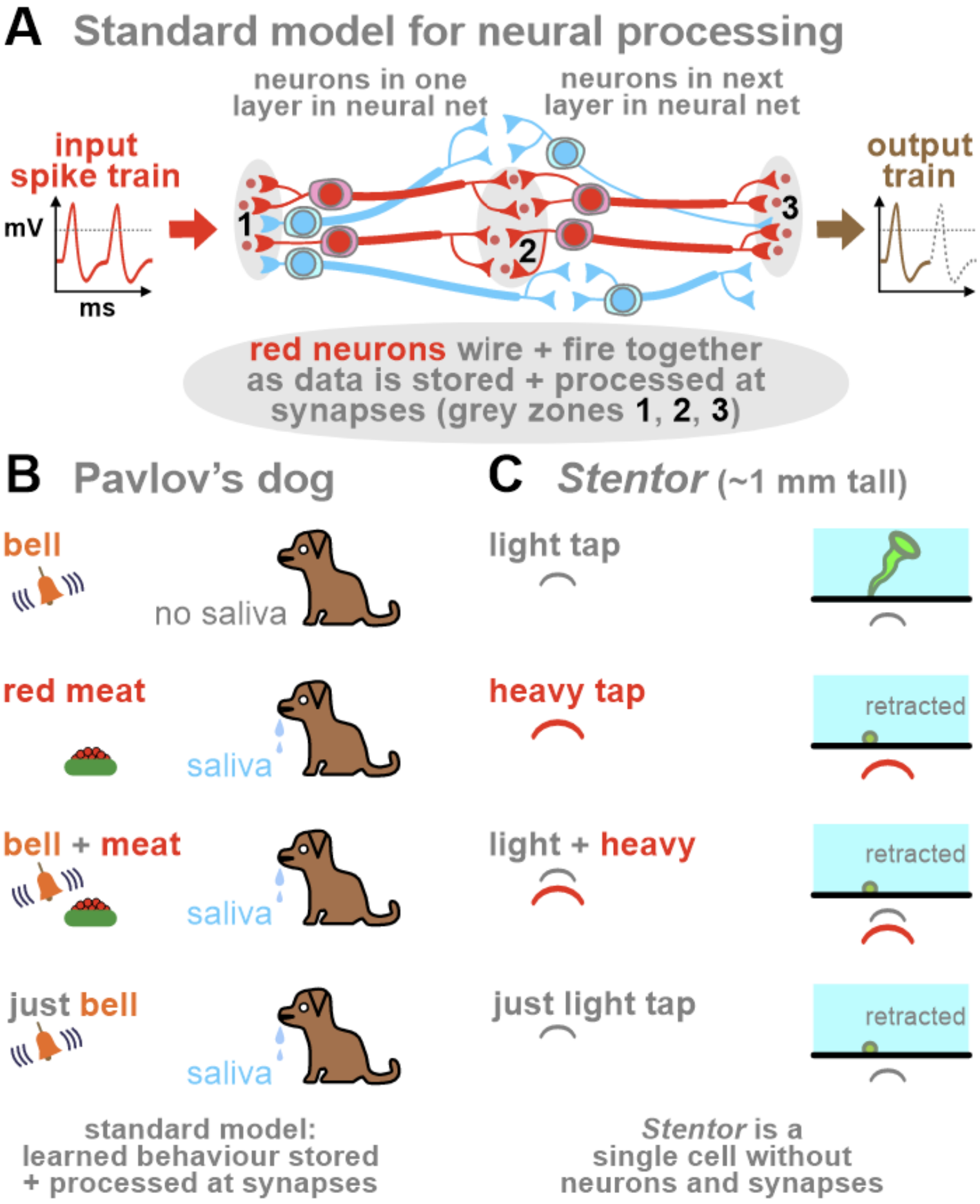

**Fig. 4. The standard model for memory storage and processing.** (**A**) The model. Data is both stored (as engrams) and processed in synapses in neural nets. Here, an input spike train (left) induces vesicular traffic (brown circles) that passes across synapses between red neurons in two layers in the net (red neurons had previously become wired together). Processing yields an altered spike train (right). Blue neurons are part of another circuit storing a related memory. Iconography adapted from (*71, 113*). (**B**) Pavlov’s conditioning experiment from the viewpoint of the standard model. The dog did not salivate on hearing a bell, but did when presented with red meat. After repeatedly ringing the bell when serving meat, the dog learned to salivate in response to the bell alone. The physical trace of the learned memory (an engram) is contained in strengthened synapses that ensure particular neurons wire and fire together (red set in panel A). Adapted from (*71*). (**C**) One exception. *Stentor* provides an example of a conditioned response that cannot be explained by the standard model (it is a single cell lacking neurons and synapses). If a dish with *Stentor* growing on the bottom is tapped lightly, there is initially no response; a heavy tap induces retraction. Conditioning (light + heavy taps) ‘trains’ *Stentor* to retract in response to just a light tap (*94*).

I illustrate this model by considering Pavlov’s conditioning experiment (**Fig. 4B**). Initially, Pavlov’s dog did not salivate on hearing a bell, but did when presented with red meat. After training – by ringing the bell when serving meat – it learned to salivate on just hearing the bell. Then, training leads to selected neurons becoming wired together (due to long-lasting molecular changes at synapses – engrams), as co-wiring stores the memory.

Despite some acceptance of this model, many suggest there is little direct evidence for it (e.g., *88–90*). I now describe three types of evidence pointing to this model missing something big. First, nearly all macromolecules other than DNA turn over in months or less, so how can (DNA-free) synapses retain memories stably for decades (*91*)? Could nuclear DNA store engrams by recombining sequences much as lymphocyte progenitors do when recording ‘memories’ of antigens? However, there is no evidence for such rearrangements during memory acquisition (but uncorrelated sequence changes can occur; *92*). Consequently, Crick proposed that incredibly stable biochemical circuits must preserve information despite turnover – perhaps involving kinase-based deposition of phosphate groups on newly-made proteins (*91*; for additional error correction, see *93*). Even so, other mechanisms are continually suggested: for example, with engrams being stored in modified DNA, RNA, or epigenetically-marked chromatin. However, all these require ways of transferring sensory data from synapses into nuclei, and recalled data back out to motor synapses. As a result, such models are not widely accepted (reviewed in *71*). Another possibility is that co-wiring exploits the only other system that can ensure that memories endure stably, namely the cell-fate system (*71*). Then, for example, the red circuit in **Fig. 4A** became wired together because its cells had ‘differentiated’ and so were in deep valleys where they expressed red proteins in red synapses that could stabilize appropriate connectomes for decades.

Second, many simple organisms lack synapses and neurons but nevertheless still ‘learn’ and ‘remember’ – and so cannot use mechanisms envisaged in the standard model (*88, 89*). *Stentor* is a single cell shaped like a trumpet that provides one example (**Fig. 4C**; *94*). When plankton (its food) floats into the trumpet, the orifice contracts and the plankton is digested. *Stentor* does not initially respond to a weak tap on the bottom of its dish, but it retracts into a ball with a strong tap (which mimics the pressure wave induced by an approaching predator). If weak and strong taps are paired, *Stentor* ‘learns’ that a strong tap might follow a weak one – and now just a weak tap induces retraction. This conditioned response is much like that of Pavlov’s dog. This evidence points to a sophisticated non-neuronal memory system that probably depends on $Ca^{2+}$-mediated signaling (*95, 96*).

Third, Zheng and Meister calculated an upper bound for memory capacity of our brains (*43*): they multiplied synapse number ($\sim 10^{14}$) – places where memories are stored in the standard model – by dynamic range/synapse (~5 bits). This gives ~50 TB. They then calculated how much of this capacity was filled with data. As central processing involves data transfer at ~10 bits/s, if I soak up data at this rate every day for 100 y without sleeping, all my memories would fill <4 GB. Since this capacity (~50 TB) and stored data (<4 GB) are each so ludicrously small, it must mean there is massive inter-leaving of different memories in still-unthought-of ways, and/or that one/both numbers are incorrect, and/or that other memory systems must exist.

Now consider a speculative addition to the standard model that specifies what these unknown systems might be (*71*). It was provoked by two remarkable facts. First, brains cells are transcriptional hyperactive: they express more eRNAs than any other tissue in the FANTOM5 mouse dataset (*97*), more mRNAs than fibroblasts (*98*), and extraordinary numbers of long non-coding, micro, and circular RNAs (*99*). As most brain cells do not divide, this points to a critical – and unexplained – role for transcription in brain function. Second, we know that action potentials can modify $Ca^{2+}$ waves, and *vice versa* (**Fig. 1Bi**, bottom), and that wave propagation depends on active channels/pumps. We also know that waves can enter nuclei (*100*) where they stimulate transcription within seconds (*101*) by releasing the large numbers of engaged polymerases that happen to be paused (*102*). This means that some clusters must contain components of the $Ca^{2+}$-signaling toolkit able to detect incoming waves. This makes it likely that clusters also contain related components able to generate new waves. Note that nuclear $Ca^{2+}$ signaling is required for long-term memory formation in flies to mammals (*103, 104*).

These two remarkable facts lead to the additional idea that some long-term neural memories might be stored in (and retrieved from) the only other system able to store/process data stably for decades – DNA clusters making RNAs specifying cell fates (*71*). Storing (‘writing’) memories would involve waves altering transcription (in the ways described above) to create new tengrams (**Fig. 5A**). Recalling (‘reading’) memories is the only speculative part of this additional idea: namely, that ongoing transcription can modify passing $Ca^{2+}$ waves. However, there is a plausible – but still-unproven – mechanism for this. Consider the stoichiometry of the transcription reaction: pyrophosphate (PPi) and negative charge are by-products (**Fig. 5B**). Consequently, the many polymerases active in a cluster inevitably generate local concentrations of PPi and charge. The PPi is quickly cleaved into two monophosphates, and the charge neutralized. However, whilst both persist, each PPi can chelate one $Ca^{2+}$ ion (apparent $K_d$ ~1 μM), and negative ions can neutralize $Ca^{2+}$ ions. Therefore, heights of passing $Ca^{2+}$ waves should fall as they pass clusters. Waves might also be amplified if clusters contain pumps able to inject previously-caught $Ca^{2+}$ ions into waves (perhaps using a locally-active regime; *34*). Then, clusters can both store information (as newly-written tengrams become engrams), and process it (by modifying passing waves).

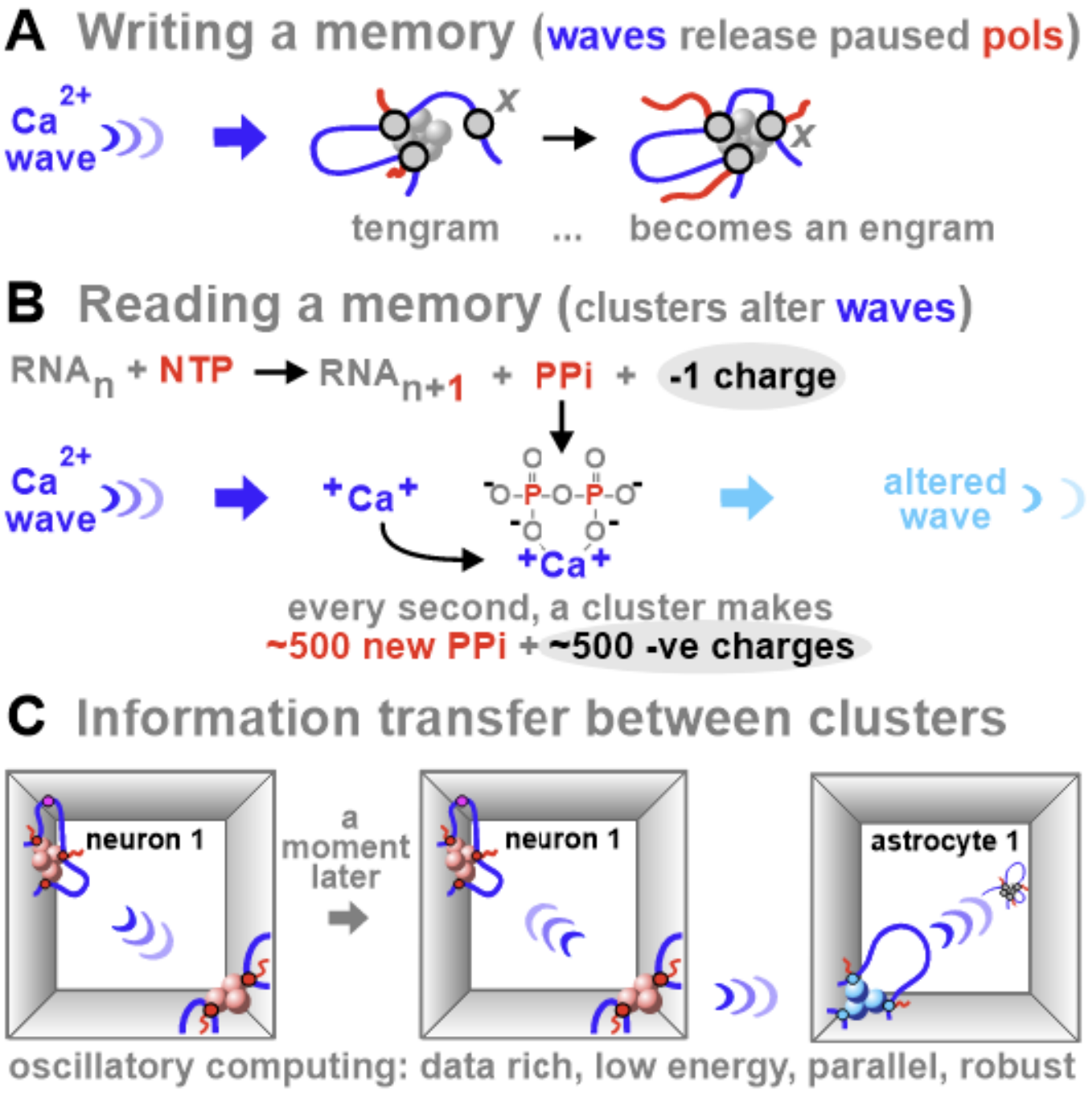

**Fig. 5. Data transfer to and from clusters.** Adapted from (*71*). (**A**) Writing a memory. Waves are information carriers known to immediately release paused RNA polymerase (pols), and so modify transcription. Here, two polymerases restart, and inactive *x* initiates. Consequently, a tengram can acquire information from a passing wave, and so could store an engram. (**B**) Reading a memory. RNA polymerases create local concentrations of PPi and negative charges that act as $Ca^{2+}$ ion sinks, and so could alter shapes of passing waves. Here, a polymerase adds a nucleotide, as one PPi is released with a net charge change of -1. One PPi can chelate one $Ca^{2+}$ ion, and negative charges neutralize $Ca^{2+}$ ions. Clusters of 10 polymerases generate more PPi and negative charges. Values calculated assuming polymerization at 50 nucleotides/s; they provide lower bounds, as polymerase I clusters in HeLa cells contain ~500 active enzymes and so generate ~50x more PPi + charge (*75*). Therefore, wave shape could change on passing a cluster, so providing a way of retrieving information from a cluster. (**C**) Calcium-signaling systems behave as oscillatory computers that transfer/process information as waves travel between nodes. Here, a wave travels from one node/cluster to another where it alters transcription and activates pumps that – a moment later – generate new waves that travel back, or onwards to clusters in the same nucleus (not shown), and even nuclei in other electrically-connected cells.

This speculative addition brings significant advantages (*71*). First, the standard model sees neuronal synapses as the sole data-storage sites; this adds some/all of the thousands of clusters within each neuronal nucleus, plus other clusters in other nuclei in all other cells in our brains providing they are electrically linked by $Ca^{2+}$ waves – as many are (e.g., astrocytes, oligodendrocytes, microglia, some interneurons; *30, 31, 36, 90, 105, 106*). Second, there is no von Neumann bottleneck between data storage and processing as the two occur together (*1–3*). Third, all-or-none action potentials in spike trains are essentially digital signals with data content defined by spike timing and rate; this contrasts with the digital-analogue dualism of $Ca^{2+}$ waves that have an added amplitude content (*40–42*). Fourth, oscillations are central to $Ca^{2+}$ signaling in other cell types (*38, 107*), so the system probably exploits the many advantages of oscillatory computing that include ultra-low energy operation, massive parallelism, rich representational capacity, and robustness; **Fig. 5C**; *108*). Moreover, oscillatory systems can sustain dynamic states remarkably stably: for example, phase-locking between the Moon’s rotation and orbit keeps the same face directed towards Earth over millennia. In **Supplementary Materials**, I derive from first principles (**Fig. S1**) plausible properties of an oscillatory computer that could support ~8 independent channels (**Fig. S2**) by injecting only 5–184 $Ca^{2+}$ ions/s into each cluster to sustain oscillations (**Table S1**); I also outline how this computer might enable *Stentor* to recall previous escapes from predators (**Fig. S3**), Pavlov’s dog to salivate after training (**Fig. S4**), and us to remember our date of birth (**Fig. S5**). Fifth, in the standard model, one major connectome links neurons through vesicular traffic; this idea adds a myriad of $Ca^{2+}$-based connectomes linking many other brain cells (*90, 109, 110*), with a corresponding increase in network complexity – especially when one astrocyte can contact ~$2x10^6$ synapses (*111*). These advantages combine to facilitate data processing in many different parts of our brains, for example in inter-neuronal synapses (with storage in traditional engrams; *72*), in connections between neurons and astrocytes (with storage in ‘asteroengrams’; *90*), in connections between all other electrically-linked cells, as well as in nuclear clusters (with storage in tengrams and oscillatory circuits; *71*).

## Conclusions

I conclude that DNA outperforms silicon in various ways. For example, the main job of both media is to store information, and one gram of DNA does this much better than one gram of silicon. Consequently, DNA is likely to become the medium of choice for long-term storage, as just 10 kg could hold all the world’s data accumulated by 2050 (*16, 17*). DNA also encodes and processes information in two general ways (**Fig. 6**). The first is the familiar one: the 1D base sequence specifies transcript sequence (and so amino acid sequence). The second depends on reading this base sequence (in the presence of appropriate transcription factors) so 4 physical forces, allied to the intrinsic flexibility of DNA, ensure the 1D string spontaneously self-assembles into transcriptionally-active clusters. This occurs inevitably without needing additional and complex biochemical circuitry. These clusters constitute nano-wired DNA computers making eRNAs and mRNAs specifying cell fate, and ultimately tissue type. These two ways underpin this DNA rhapsody. The third is speculative: these clusters may also store/process information as we remember and forget. In other words, transcription factories fire together, wire together, and compute together. If so, this rhapsody soars much higher.

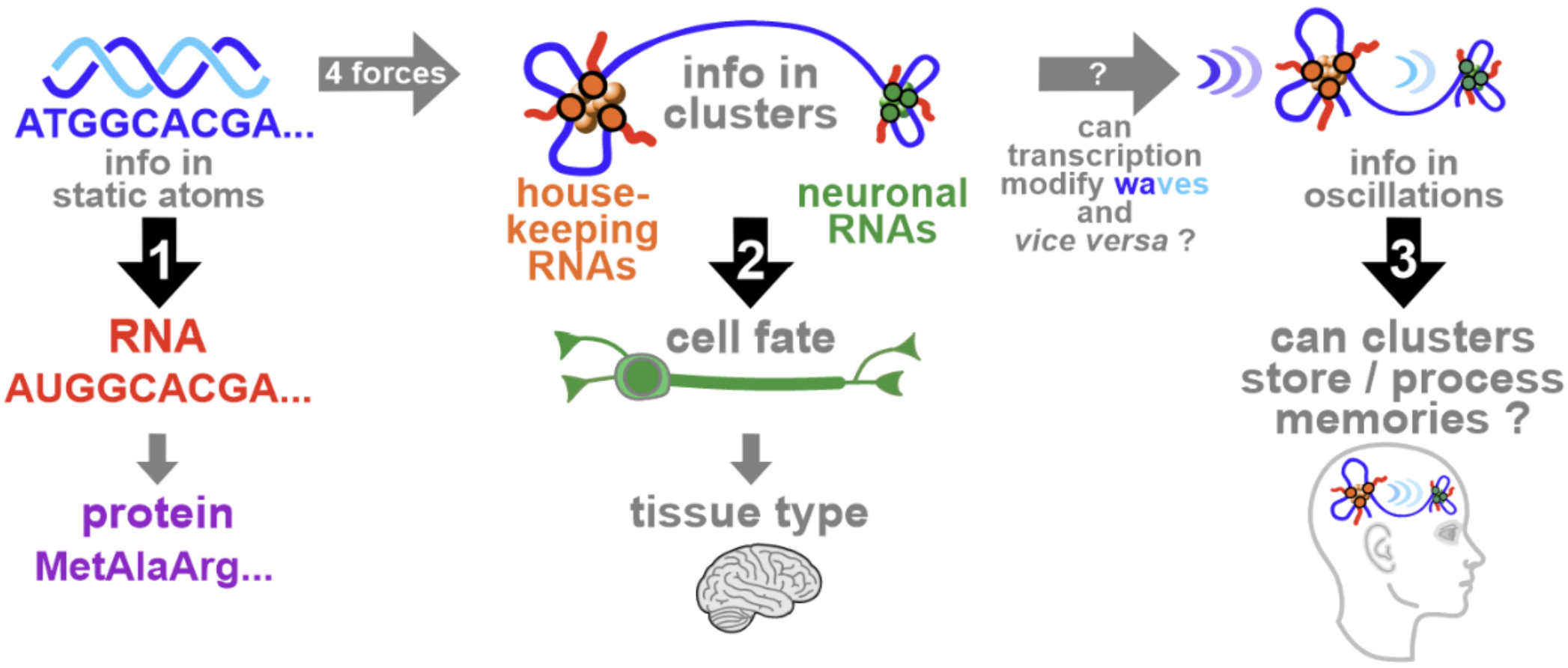

**Fig. 6. Types of data encoding/processing by DNA.** Information: info. 1. Information in static atoms in the base sequence specifies transcript sequence (and so protein sequence). 2. Transcription factors bind to DNA, and then 4 forces allied to DNA flexibility drive bound proteins into clusters that ultimately determine when and where proteins are expressed, and so cell fate and tissue type. 3. Can transcription modify shapes of passing waves, so clusters store and process information (in oscillatory networks) when we remember and forget?

**Acknowledgments:** I thank my students and colleagues (especially Richard Boyd, Antony Galioni, Anjali Hinch, Joshua Larkin, Davide Marenduzzo, Argyris Papantonis, Indika Rajapakse, Cristian Soitu, Jacob Tomek, Edmund Walsh) for discussions, and The Sir William Dunn School of Pathology at The University of Oxford for providing access to journals. During the preparation of this work, PRC used Google Gemini and Microsoft CoPilot to check arithmetic and find academic references; he then reviewed the content of these references. Gemini also contributed to drawing outlines of the human brain and head. PRC takes full responsibility for the content of this submission.

**Funding:** None.

**Author contributions:**

Conceptualization: PRC

Visualization: PRC

Writing: PRC

**Competing interests:** PRC declares that he has no competing interests.

**Data, code, and materials availability:** All data are available in the main text or Supplementary Materials.

# Supplementary Materials

## Speculative properties of an oscillatory neural network built around transcription factories

### *Deducing properties of a biological oscillatory neural network from first principles*

Oscillatory computers use coupled oscillators to process continuous signals through collective synchronization, often more efficiently than digital computers manipulating discrete symbols sequentially (*108*, *114–116*). In many implementations, programming involves specifying strengths of inter-oscillatory interactions defining energy landscapes: computation then emerges as coupled oscillators self-organize towards low-energy attractor states representing solutions. This process is conceptually similar to cell differentiation, where cells traverse Waddington landscapes towards their stable fates (**Fig. 3Bi**). Here I deduce properties from first principles of a hypothetical oscillatory neural network (ONN) built around transcriptionally-active clusters/nodes that signal to each other via diffusing $Ca^{2+}$ waves. I assume clusters in this biological ONN (bONN) contain machinery for sensing incoming waves and ejecting $Ca^{2+}$ ions to modify waves, and that evolution has maximized computing power. The strategy is based on the idea that signaling in any ONN is inevitably constrained by critical length scales (**Fig. S1**).

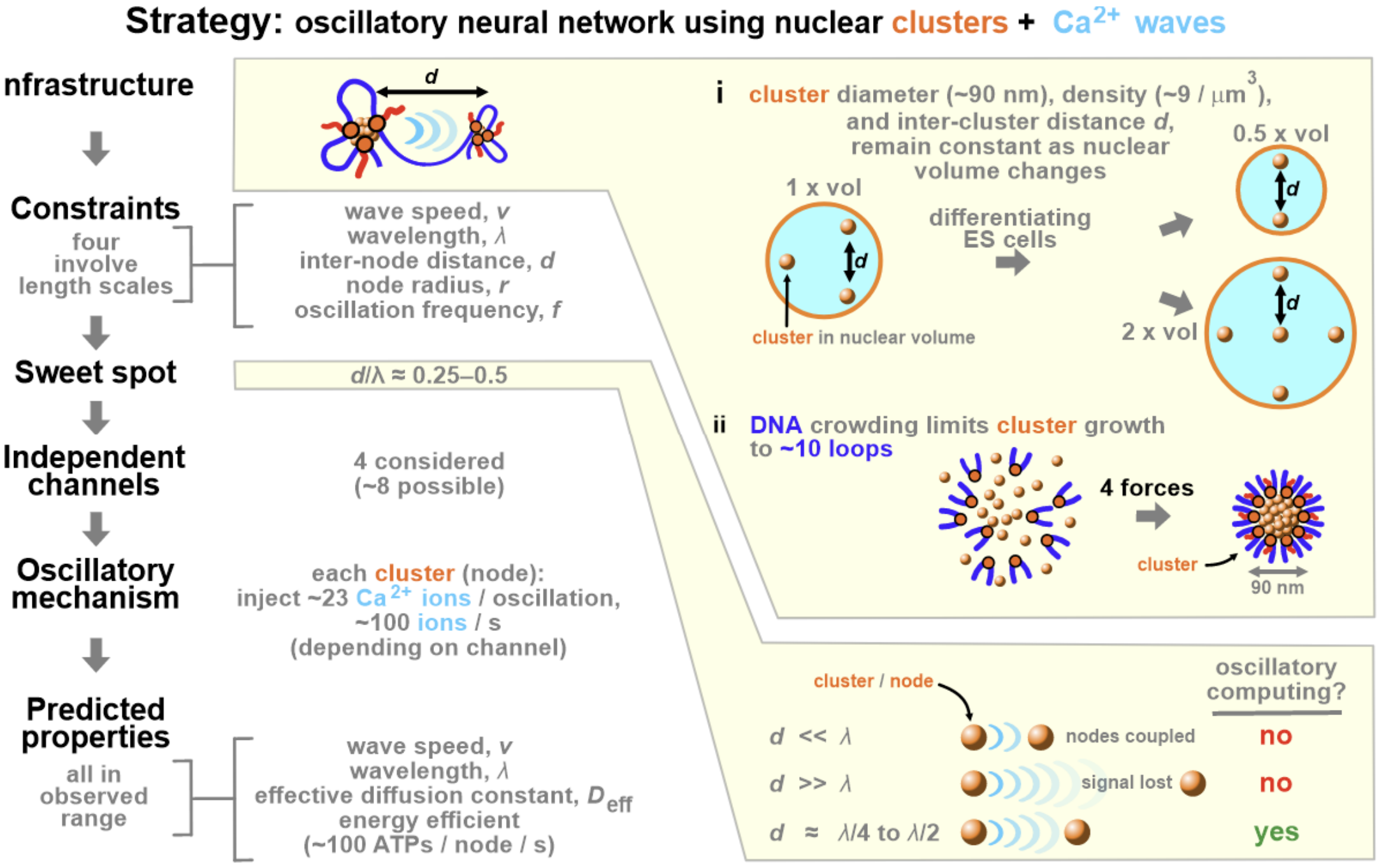

**Fig. S1. Critical length scales determine bONN properties.** Inset at top right: (i) Experiments show 3 critical properties of clusters remain unchanged as an ES cell (with 3 clusters in volume shown) differentiates and nucleoplasmic volume halves or doubles (here with 2 or 5 clusters). (ii) Theory indicates that clusters grow up to a diameter limited by molecular crowding. Inset at bottom right: oscillatory computing is only possible in a ‘sweet spot’ where $d/\lambda \approx 0.25–0.5$ (so $d \approx \lambda/4–\lambda/2$) to give phase delays of ~90°–180°.

Nodes in this bONN are based on transcription factories (clusters) found in the nucleoplasm of mouse embryonic stem (ES) cells (*117*). There are $N_{nodes} \approx 5,000$ in a volume equivalent to that of a sphere (diameter ≈ 10 µm); node diameter is ≈ 90 nm, and density ≈ $9/\mu m^3$ (**Fig. S1**, inset at top right). These ES cells can differentiate into cells with double or half the nucleoplasmic volume (and double or half the transcriptional activity); then, cluster diameter and density, plus inter-cluster distance all remain unchanged. Additionally, clusters in HeLa cells, human umbilical vein cells in the G1 phase of the cell cycle, and newt cells with 11-fold larger genomes have similar diameters, densities, and inter-cluster distances (*75, 117*). Therefore, cluster number scales with nucleoplasmic volume and genome size. Unfortunately, we do not have equivalent data for any brain cell, but such conservation points to their clusters having similar diameters, densities, and inter-cluster distances. Moreover, the 4 forces driving clustering (**Fig. 2A-D**) are general ones, and molecular crowding should limit cluster diameter at the point where it becomes difficult to pack more than ~10 DNA segments around each cluster (**Fig. S1**, bottom of top inset; *55*). I conclude that bONNs in human brain cells have nodal diameters, densities, and inter-node distances like those in mouse ES cells.

Computing power in any ONN is constrained by wave speed $v$, oscillation frequency $f$, wavelength $\lambda$, node radius $r$, and mean inter-node distance $d$ (*108, 118*). With 9 nodes/$\mu m^3$ and a random (Poisson) spatial distribution, $d \approx 0.3$ μm. When $d \ll \lambda$, neighboring nodes experience nearly identical signals and the network functions as a broadcaster rather than a computer (**Fig. S1**, inset at bottom right). When $d \gg \lambda$, communication becomes unreliable due to wave decay. Computation only becomes possible between these extremes. In this Goldilocks zone, the dimensional ratio $d/\lambda$ determines the phase offset between waves, where $\Delta\phi = 2\pi d/\lambda$. In this sweet spot, $d/\lambda \approx 0.25–0.5$, giving $\Delta\phi \approx \pi/2–\pi$ (90°–180°). Thus, this bONN – like all ONNs – exploits the computational sweet spot where interference, synchronization, threshold modulation, and waveform transformation remain compatible with reliable communication.

Imagine every cluster has the potential to communicate with all its nearby neighbors, like cluster 1 in **Fig. S2A** (for simplicity, signals from clusters 2–9 are not shown). We know that speeds ($v$) of intra-cellular $Ca^{2+}$ waves in neurons and astrocytes are ≈ 1–5 μm/s (*119*). As $\lambda = v/f$, when $d$ is 0.3 μm and $v$ is 1–5 μm/s, the sweet spot (where $d/\lambda \approx 0.25–0.5$) corresponds to $\lambda \approx 0.6–1.2$ μm and $f \approx 0.8–8$ Hz.

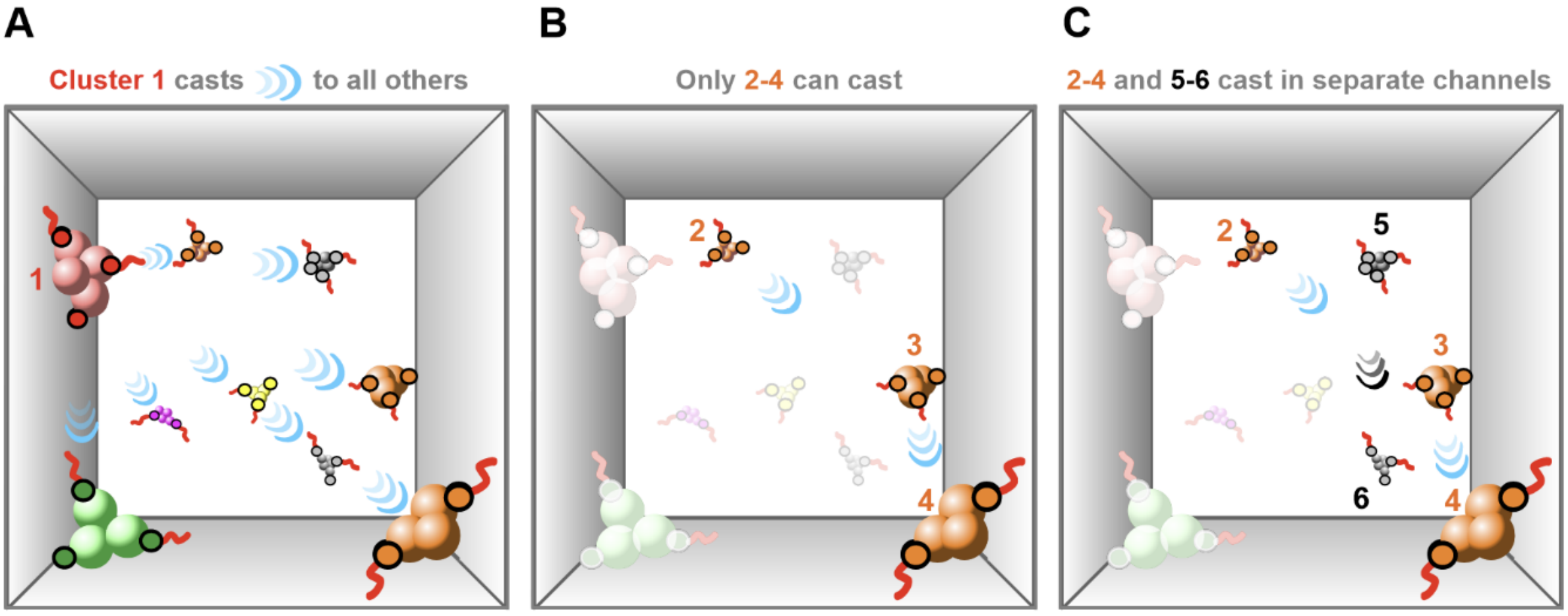

**Fig. S2. Clusters can use different frequencies to signal (‘cast’) to subsets of clusters.** Each panel reproduces clusters shown in Fig. 2E. (**A**) Red cluster 1 casts (blue waves) to 8 others of various colors. (**B**) Only orange clusters cast (blue waves). Here, orange 2 casts to orange 3, and 3 to orange 4; all others are shown partially masked. (**C**) Orange and grey clusters cast using different frequency bands. Here, orange 2, 3 and 4 use one band (blue waves), grey 5 and 6 using another (grey waves); all others are shown partially masked.

Now imagine only some clusters signal (perhaps just orange 2, 3, and 4 in **Fig. S2B**). With 3, 1, and 0.1 signaling clusters/$\mu m^3$ (so $d \approx 0.46$, 0.62, and 1.34 μm, respectively, and $N_{nodes} \approx 1,667$, 556, and 56), frequencies required to maintain the sweet spot shift accordingly (**Table S1**). All these frequencies fall comfortably in the range seen *in vivo* (i.e., 0.01–8 Hz; *120–122*).

| Node density (nodes/$\mu m^3$) | Sweet-spot frequency (Hz) | $Ca^{2+}$ ions per oscillation (number) | $Ca^{2+}$ ions/s (number; $N_{ions/s}$) |
| --- | --- | --- | --- |
| 9 | 0.8–8 | ~23 | 18–184 |
| 3 | 0.6–5.6 | ~23 | 14–129 |
| 1 | 0.4–4.2 | ~23 | 9–97 |
| 0.1 | 0.2–1.9 | ~23 | 5–44 |

**Table SI. Some properties of the bONN.** In every row, $d/\lambda$ = 0.25–0.5. The phase offset between neighboring nodes is given by $\Delta\phi = 2\pi d/\lambda$, yielding $\Delta\phi \approx \pi/2$–$\pi$ (90°–180°). This is the computational sweet spot for oscillatory computing.

Differences in $f$ dramatically expand the repertoire of oscillatory computing (*108*, *114–116*). When differences are small, oscillators phase-lock or partially entrain, enabling coherent wave propagation, interference, and collective computation. When moderate, oscillators interact to produce beats and nested rhythms. When large, oscillators decouple. Furthermore, the spectrum of any transmission medium can be partitioned into distinct channels using different frequencies to allow separate ONNs to run simultaneously, either independently or coupled via Kuramoto synchronization (*115, 116*). Note that such data transfer is analogous to simultaneous broadcasting of classical and pop music on different radio channels, and that slow and fast $Ca^{2+}$ oscillations co-exist in many cells – including astrocytes (*119, 122*). The number of independent channels, $N_{channels}$, is limited by the available frequency range (here, 0.2–8 Hz), channel bandwidth (e.g., 1 Hz), and minimum frequency separation $|\Delta f|$ needed to avoid locking (*115, 116*). We conservatively take $|\Delta f| \approx 1$ Hz $\gg K/2\pi$, where $K$ is effective coupling strength set by diffusion, buffering, pump strength, and node spacing. A standard packing limit is given by $N_{channels} \approx (f_{max} - f_{min}) / \Delta f_{min}$, where $\Delta f_{min}$ is the minimum frequency separation required between adjacent channels to prevent locking or entraining (*115, 116*). With $f_{min}$ = 0.2 Hz, $f_{max}$ = 8 Hz (**Table S1**), and $\Delta f_{min}$ = 1 Hz for safe separation, $N_{channels}$ is ≈ 8. Then, different subsets of nodes could plausibly support 8 independent oscillatory channels using different frequency bands. For example, in **Fig. S2C**, orange clusters 2–4 might signal using one channel, and grey clusters 5 plus 6 using another.

Oscillations at a node can be sustained by varying the local $Ca^{2+}$ concentration $\Delta C$ by injecting $Ca^{2+}$ ions into its volume ($3.8x10^{-19}$ $L$) at a rate dictated by oscillation frequency. The resting concentration of free $Ca^{2+}$ ions (~100 nM) doubles transiently during an oscillation (*30*), giving $\Delta C \approx$ 100 nM. This increase occurs against a backdrop of high nucleoplasmic buffering, so the ion flux needed to generate $\Delta C$ is strongly affected by the binding ratio $\kappa_m = \Delta[Ca^{2+}]_{bound} / \Delta[Ca^{2+}]_{free}$, where $\Delta[Ca^{2+}]_{bound}$ and $\Delta[Ca^{2+}]_{free}$ are net changes in bound and free fractions during an oscillation. Measured neuronal $\kappa_m$ values are ≈ 100–4,700 (*123*); high concentrations of chromatin and proteins like calreticulin plus calmodulin ensure values in nuclear microdomains are at the high end of this range (*124*).

An unbuffered 100 nM elevation $\Delta C$ would require injection of only ~0.023 free ions into node volume. This would place the system in an ultra-stochastic single-particle regime dominated by shot noise – making it useless for error-free data transfer. Buffering resolves this: with $\kappa_m$ ≈ 1,000, any given ion spends 99.9% of its time bound to a buffer like chromatin or calmodulin, and 0.1% is free. Now $\Delta C$ needs addition of ≈ 23 ions. This smooths out single-ion noise, and generates an effective concentration that supports graded changes rather than binary jumps. As a free ion diffuses just a few nanometers down its concentration gradient away from a node, the local free concentration drops; this prompts the buffer to instantly release another ion to restore equilibrium. Consequently, wave progression is driven by dynamic exchange of all 23 ions binding and unbinding successively down the path to the next node – and not by consistently-free ions. In other words, heavy buffering suppresses single-particle noise and slows wave velocity to the sweet-spot frequency. Furthermore, because sweet-spot wavelengths scale directly with inter-node spacing, the interaction sphere around any given node (radius $\approx 2d$) consistently encompasses ~7–8 immediate sweet-spot neighbors across high- and low-density regimes (geometric considerations ensure only ~1–2 internal nodes out of 5,000 will be beyond sweet-spot range).

The number of ions/s, $N_{\text{ions/sec}}$, needed to maintain oscillations is the single-cycle number (here, 23) multiplied by oscillation frequency, $f$. **Table S1** gives $N_{\text{ions/sec}}$ for our 4 sweet-spot bands. The resulting range (5–184 ions/s) is consistent with estimates needed to initiate waves in cytoplasmic microdomains (*125–127*). Note that doubling $\Delta C$ proportionally doubles $N_{\text{ions/sec}}$.

Inter-nodal propagation speed in any ONN arises directly from its geometry and oscillatory dynamics. In the sweet-spot (where $d/\lambda \approx 0.25–0.5$), $v = \lambda f \approx (2 \text{ to } 4)df$. Our 4 node densities (0.1–9 nodes/$\mu m^3$), node spacings (0.3–1.34 $\mu m$) and frequencies (0.2–8 Hz) define the bONN’s operating envelope, and yield $v \approx 0.5–10$ $\mu m/s$. This range overlaps that seen experimentally in neurons and astrocytes (*114*). Since the envelope was partly derived from observed speeds, this overlap serves as a consistency check, confirming that geometric and dynamic assumptions are biophysically plausible.

The effective diffusion constant $D_{\text{eff}}$ governing inter-nodal signaling follows from the standard relation $v \sim \sqrt{(D_{\text{eff}}/\tau)}$, where the characteristic timescale is oscillation period $\tau = 1 / f$. This yields $D_{\text{eff}} = v^2\tau = v^2 / f$. Applying mid-range values ($v = 2$ $\mu m/s$, $f = 1$ Hz) gives $D_{\text{eff}} = 4$ $\mu m^2/s$, consistent with slow, buffered, inter-node $Ca^{2+}$ diffusion. I now extend analysis to wave progression across the whole bONN, so diffusion constants can be compared with experimentally-determined ones.

Biochemical reactions impose delays at each node as signals pass through the network. For example, $Ca^{2+}$ sensing and release require $\tau_{\text{local}} \approx 40$ ms, based on $Ca^{2+}$binding to calmodulin (10–40 ms; *128*), RyR1 gating (20–50 ms; *129*), and channel-burst duration (5–20 ms; *130*). Geometric constraints ensure that the number of nodes encountered on the shortest path across the bONN, $N_{\text{path}}$, is ~33 nodes at our highest density, and ~7 at our lowest; this gives accumulated delays of 1.32 and 0.28 s, respectively. Then, propagation involves generating a wave at the first node, diffusion (involving $Ca^{2+}$ binding and unbinding) to nearest sweet-spot neighbors, injecting new ions that reinforce wave progression, and so on along the path. As a result, information in a wave ‘hops’ from node to node. Defining global propagation time as $T_{\text{global}} = \tau_{\text{osc}} + (N_{\text{path}} \text{ x } \tau_{\text{local}})$, the global diffusion constant is $D_{\text{eff, global}} \approx D_{\text{eff}}(\tau_{osc} / T_{\text{global}})$. Using $\tau_{\text{osc}} = 1$ s ($f = 1$ Hz) and $D_{\text{eff}} = 4$ $\mu m^2/s$, the high-density case gives $D_{\text{eff, global}} = 1.7$ $\mu m^2/s$, and the low-density one 3.1 $\mu m^2/s$. To put these values in perspective, a theoretical baseline for heavily-buffered local diffusion follows from $D_{\text{eff}} = D_{\text{free}} / (1 + \kappa_{\text{m}})$ (*131*). Given an unbuffered diffusion constant $D_{\text{free}} = 220–600$ $\mu m^2/s$ (spanning cytosolic extract to pure water at 37°C; *132, 133*) and $\kappa_{\text{m}} = 1,000$, this yields a theoretical lower limit of $D_{\text{eff}} \approx 0.2–0.6$ $\mu m^2/s$. Although a direct experimental value for $D_{\text{eff, global}}$ in brain nuclei remains unavailable, line-scan imaging of cytoplasmic waves entering hepatocyte nuclei yield a $D_{\text{eff, global}}$ of 14–22 $\mu m^2/s$ (*134*). Consequently, $D_{\text{eff, global}}$ in this bONN is above the theoretical floor while reflecting kinetic delays imposed by nodal processing, when compared to unconstrained propagation in hepatocyte nuclei.

I began with the assumption that free $Ca^{2+}$ ions carry signals. I now suggest stably-bound ones probably do so too. Thus, free $Ca^{2+}$ ions bind to calmodulin (4 per molecule) faster than any other physiological buffer, and – as calmodulin diffuses the 0.3 $\mu m$ between two high-density nodes in 5–10 ms ($D \approx 10–20$ $\mu m^2/s$; *135*) – it travels ~10-fold faster than free (and smaller) ions that are slowed by binding and dissociation. Additionally, on reaching a cytoplasmic microdomain target, calmodulin can both enhance and suppress ion fluxes there (*136, 137*). Since waves release paused RNA polymerases through calmodulin-mediated signaling (*101, 102*, *124, 138*), this abundant and small nuclear protein could carry information between nodes, modulate information progression at (and between) nodes, and increase $D_{\text{eff, global}}$. Therefore, Ca-loaded calmodulin is probably a better information carrier than free ions, and I suggest it will be exploited by bONNs.

Increasing the number of nodes along the shortest path increases computing power by increasing the number of waveform transformations. However, it increases propagation delays, and so reduces data transfer. Therefore, circuits requiring faster throughput are likely to involve fewer nodes.

The cytoplasmic calcium-induced calcium release (CICR) system relies on large $Ca^{2+}$ stores in the endoplasmic reticulum (*30*). It has fast diffusion ($D \approx 20–30$ $\mu m^2/s$; *139*), high-amplitude transients ($\Delta C \approx 200–1,000$ nM), fast waves (10–75 $\mu m/s$ in astrocytes), high ion fluxes ($10^4–10^6$ ions/s), and huge energy costs (as each ion pumped against an electrochemical gradient by PMCA and SERCA – the plasma membrane calcium and sarco/endoplasmic reticulum ATPases – costs ~1 ATP (*140*). Like all CICR systems, our bONN requires components cyclically sensing incoming waves and responding by cyclically increasing local $Ca^{2+}$ concentrations. However, it does not rely on large $Ca^{2+}$ stores, and the numbers of ions needed to sustain oscillations are remarkably low (**Table S1**). Consequently, $Ca^{2+}$ fluxes are small and local, and so unlikely to generate the runaway waves induced by the cytoplasmic CICR system. Unsurprisingly, supporting small fluxes requires little energy, as pumping one ion costs ~1 ATP (equivalent to $10^{-19}$ J/ATP). Note that the energy required to pump ~23 $Ca^{2+}$ ions during one information-dense cycle (~$23 \times 10^{-19}$ J) is less than the $10^{-16}$–$10^{-15}$ J needed to switch the simple logic state of a modern nanoscale CMOS device (*141*). Strikingly, the number of ions required to sustain oscillations (<184/s; **Table S1**) is close to the number of pyrophosphates (PPis) and negative charges created by transcription (as each node produces ~500/s of both; **Fig. 5B**). In other words, our bONN is a minimalist system in which nodes contain only a few sensors and pumps that are tuned to (and modified by) transcriptional changes.

Nodes in this bONN can move, appear and disappear – as do CICR signaling nodes in the endoplasmic reticulum. Therefore, oscillations in both are conceptually similar to those in mobile Kuramoto networks, time-varying graphs, and swarms (*142–145*).

### *Example oscillatory neural networks*

To benchmark our bONN, now compare its computing power with that of a state-of-the-art analogue computer: a coherent Ising machine that signals via time-multiplexed laser pulses and which is supported by silicon-based infrastructures (*146*). I use data from a 2,048-spin (node) version because it is available (*147*); this has been expanded to include 100,000 nodes (total volume ~3 $m^3$; *148*). All nodes communicate instantly with all others through fiber-optic cables.

Computing power in oscillatory systems is often defined as information throughput per unit energy, $C = I/P$, where $C$ is computing-power efficiency (bits/J), $I$ is total information rate (bits/s), and $P$ is power consumption (J/s; *108*). For a network with $N_{nodes}$, frequency $f$, and $M$ reliably-distinguishable waveform states/cycle/node, $I = N_{nodes} f \log_2 M$ (*149*). For the Ising machine, $N_{nodes} = 2{,}048$, $f \approx 10^7$ Hz, $M = 2$, and $P \approx 1$ W, giving $C_{Ising} \approx 10^{10}$–$10^{11}$ bits/J.

For our bONN, we conservatively assume $f = 1$ Hz (**Table S1**) and that each wave encodes information in three ways – through amplitude (just low or high), phase (leading or lagging), and burst structure (single or bursting). This gives $M = 2^3 = 8$ (and $\log_2 M = 3$). With 5,000 nodes, $I = 1.5 \times 10^4$ bits/s, which is achieved by pumping ~23 ions/node/cycle (requiring ~23 ATP equivalents; *140*), and so an energy cost of $\approx 2.3 \times 10^{-18}$ J/cycle/node. Therefore, all 5,000 nodes consume $P_{bONN} \approx 1.15 \times 10^{-14}$ W (J/s), yielding $C_{bONN} \approx 1.3 \times 10^{18}$ bits/J. Normalizing per node, the Ising machine uses ~$10^7$ bits/J/oscillator, and our bONN ~$2.6 \times 10^{14}$ bits/J/node. In other words, the bONN is over 25 million times more energy-efficient per node than this state-of-the-art analogue computer; it maximizes energy-efficiency rather than speed. Moreover, node volume in this bONN is ~$10^{17}$ times less than that of the Ising machine.

I now compare the architectural efficiency of our bONN with that of a hypothetical version of the Ising machine with the same node number (so 5,000 in both). The fully-connected topology of such an Ising analogue maximizes single-cycle computational expressivity: every node directly interacts with all other nodes instantly, through ~$12.5 \times 10^6$ pairwise connections, or ‘coupling edges’ $E$ – where $E = N(N - 1) / 2$. This enables immediate global information mixing – an architecture particularly powerful when analyzing dense unconstrained graphs, and solving traveling-salesperson problems (*148*). However, this dense topology carries two severe penalties: routing $O(N^2)$ physical channels between nodes increases network volume enormously, and driving millions of simultaneous coupling signals imposes huge energy overheads. In contrast, our bONN relies on local 'sweet-spot' wave interactions between one node and its ~7–8 nearest neighbors. This reduces the number of physical connections to an $O(N)$ linear scale (~17,500–20,000 active local wave fronts). While local connectivity limits single-hop information exchange and introduces multi-hop propagation delays (i.e., $T_{global}$), it allows the bONN to fit comfortably in a 10 µm nucleus while consuming a meager $10^{-14}$ W. Crucially, the bONN does not sacrifice access to the full network: through multi-step wave cascading, interference patterns, and frequency-partitioned Kuramoto entrainment, the bONN explores its full repertoire of $2^{5,000}$ (or $8^{5,000}$ if counting $M = 8$ states/node) spatio-temporal signaling patterns over successive wave cycles – the biophysical equivalent of traversing its entire state space across successive clock cycles. Thus, the bONN trades instant all-to-all connectivity for biophysical realizability, achieving an optimal compromise between computational capacity and energy efficiency.

Now consider how a wave-based ONN might control *Stentor*’s responses to light and heavy taps (**Fig. 4C**). Existing models typically implement conditioning through changes in connection strength (*150–152*); here, learning instead reflects increased effective transmission between nodes. Formally, transmission efficiency could increase through several mechanisms (discussed below), but we assume initially that it arises only through transmitting-node gain (e.g., by pumping more ions into a node to generate a bigger wave) or/and coupling strength (e.g., by altering $\kappa_{\mathrm{m}}$ if $Ca^{2+}$ ions carry signal, or by modifying calmodulin dynamics if this protein is the vector). This model could operate in the cytoplasm (through a CICR-like system), or through clusters in the diploid micronucleus (that would contain ~100 clusters, based on cluster density in ES cells) or its polyploid macronucleus (with many millions). Consider a simple 3-node network where node $L$ responds to light taps, $H$ to heavy taps, and $R$ commands retraction; there are also three inter-node couplings ($\mathrm{K}_{LR}$. $\mathrm{K}_{HR}$, and $\mathrm{K}_{LH}$) that can be modified by learning (**Fig. S3A**). Each node has a dimensionless activity, $0 \leq A_L, A_H, A_R \leq 1$, where 0 and 1 represent completely inactive and active nodes, respectively. Activity is a measure of local signaling that is agnostic about molecular detail. A light tap is represented by an external input that transiently increases $A_L$, and a heavy one by a larger input that increases $A_H$. Node $R$ integrates signals arriving through $\mathrm{K}_{LR}$ and $\mathrm{K}_{HR}$, and retraction occurs when threshold $T$ is reached.

This toy model might process the 4 behaviors in **Figure 4C** as follows (**Fig. S3B**). A light tap generates weak $A_L$ but the resulting signal arriving at $R$ is insufficient to reach threshold $T$, so retraction does not occur. A heavy tap generates strong $A_H$ that drives $A_R > T$, triggering retraction. All-to-all connectivity in the network also ensures that information about $H$’s activity reaches $L$ and coupling $\mathrm{K}_{LR}$; this information can contribute to learning. Pairing light with heavy taps activates $L$ and drives $R$ above threshold through the heavy-tap pathway, increasing transmission according to a Hebbian-like update rule (*151–153*), $\Delta \mathrm{K}_{LR} \propto A_L A_R$, where $\mathrm{K}_{LR}$ is an effective transmission coefficient. After training, the resulting increased transmission allows a light tap alone to raise $A_R > T$ and trigger retraction, with memory being stored as increased transmission from $L$ to $R$ (i.e., in $\mathrm{K}_{LR}$).

I now add exemplary detail. Let $n$ denote the number of paired light-plus-heavy training stimuli. Signal arriving at node $R$ is $S_R = \mathrm{K}_{LR} G_L A_L + \mathrm{K}_{HR} A_H$, where $G_L$ is the gain of node $L$. Retraction occurs when $S_R \geq T$. For simplicity, the heavy-tap pathway is assumed to be constitutively suprathreshold ($\mathrm{K}_{HR} A_H > T$), unchanged by learning, and has $A_H = 0$ in the absence of a heavy stimulus; the light-tap pathway is initially subthreshold ($\mathrm{K}_{LR} G_L A_L < T$). Learning is modeled using Hebbian-like updates, $\Delta \mathrm{K}_{LR} = \eta A_L A_R$ for coupling plasticity and $\Delta G_L = \eta A_L A_R$ for gain plasticity, where $\eta$ is learning rate. For simplicity, these updates are approximated by constant increments of 0.25 units per pairing. Then, let $A_L = 0.2$, $\mathrm{K}_{LR} = G_L = 1$, and $T = 1$. Under a coupling-only model, $\mathrm{K}_{LR}(n) = 1 + 0.25n$. Then, after 5 pairings, $S_R = 2.25 \text{ x } 0.2 = 0.45 < T$. A gain-only model, $G_L(n) = 1 + 0.25n$, yields the identical result $S_R = 0.45 < T$. In contrast, when both gain and coupling are plastic, $\mathrm{K}_{LR}(n) = G_L(n) = 1 + 0.25n$, giving $S_R = (1 + 0.25n)^2 A_L$. After 5 pairings, $S_R = 2.25^2 \text{ x } 0.2 = 1.01 > T$, so a light tap alone triggers retraction. Since node gain and coupling strength contribute independently and multiplicatively to transmission, concurrent plasticity in both variables accelerates learning relative to modifying either alone. Varying learning rate threefold in either direction changes the number of pairings needed to reach the threshold, but gain-only and coupling-only plasticity still perform similarly, whereas their combined action multiplicatively quickens learning. This suggests these ONNs may possess an additional computational advantage over conventional ones that rely primarily on coupling plasticity (*108*, *116*).

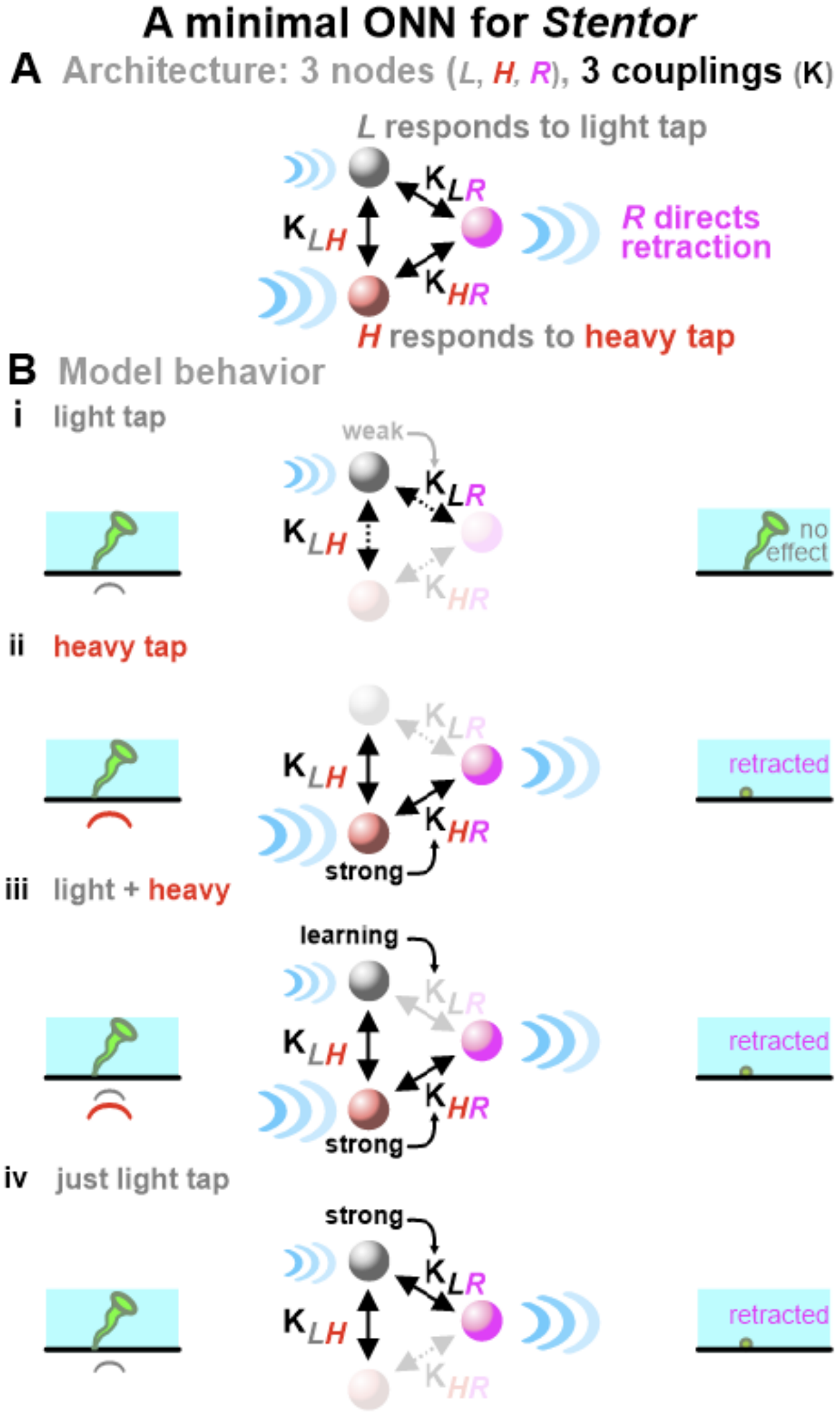

**Fig. S3. Minimal three-node ONN enabling *Stentor*'s conditioned response (Fig. 4C).** This ONN could be cytoplasmic or nuclear. (**A**) Architecture. There are three oscillatory nodes: *L* senses $Ca^{2+}$ waves induced by a light tap, *H* by a heavy one, and *R* outputs waves inducing retraction. Three pairwise couplings connect nodes ($K_{LR}$, $K_{HR}$. $K_{LH}$). Couplings can be weak, strong, or absent depending on ONN state. (**B**) Model behavior across 4 conditions. Dominant pathways are indicated (reduced transparency indicates inactive/weak ones). (**i**) A light tap (before learning) generates a low-amplitude wave sensed by *L*; it responds, but ongoing signals are too weak to activate *R* – so *Stentor* remains extended. (**ii**) A heavy tap activates *H* which generates signals driving *R* above the retraction threshold. Information that *H* is active also reaches *L* through $K_{LH}$. (**iii**) Light plus heavy taps (the learning phase) activate both *L* and *H*. Repeated pairing strengthens transmission from *L* to *R*, but $K_{HR}$ remains dominant in driving retraction. (**iv**) A light tap after training activates *L*, as increased transmission from *L* to *R* now drives *R* above the retraction threshold.

Recall that activity in this toy model is agnostic to molecular detail; I now incorporate into it the ion fluxes estimated in **Table S1**. Thus, inactive, weakly-active, and strongly-active states could correspond to 0, 5–20, and 20–200 ions/s, respectively. Learning is then accompanied by conversion of a previously subthreshold signal arriving at *R* (<5–20 ions/s) into a suprathreshold one (>20 ions/s). Of course, adding more nodes of each kind should increase robustness and pattern recognition through emergent network behavior (*154*). In a cytoplasmic bONN, memory would require a mechanism stabilizing enhanced transmission. If nuclear, memory could be partly stored (see below) in persistent tengrams that became engrams.

As discussed above, transmission efficiency can be increased by boosting transmitting-node gain and coupling strength; additional ways include changing: (i) receiving-node sensitivity (e.g., through $G_R$ via arriving calmodulin; *135–137*), (ii) receiving-node temporal integration (e.g., at *R*, again through calmodulin; *135*, *137*), (iii) phase alignment between nodes to ensure signals arrive consistently at favorable phases (analogous to the phase-locking that keeps the same side of the Moon facing Earth; *114–116*, *142–145*), (iv) resonance tuning (e.g., by shifting a node's oscillation frequency toward that of incoming waves, thereby increasing responsiveness; *108*, *114–116*), and (v) network rewiring (e.g., through increased firing of particular neuronal promoters encoding eRNAs and mRNAs; *101*, *138*). I would expect *Stentor*’s bONN to exploit several or all of these mechanisms simultaneously, with effects potentially combining super-additively or multiplicatively (*108*, *114–116*, *155*). More generally, memories in this bONN might reside in both dynamic molecular structures (factories) and persistent dynamic states (stable oscillations). Learning could modify either or both, with computation emerging through waveform transformations within and between nodes.

The logic of this toy model can be applied to Pavlov’s dog (**Fig. S4**), where central ONNs receive action potentials from peripheral auditory/visual circuits before outputting action potentials to salivatory circuits. Each node in the toy ONN would now represent many central nodes specializing in processing data in different pathways. Node *B* responds to the bell and *M* to meat, while *S* directs salivation. These 3 nodes correspond directly to *Stentor’s* *L*, *H*, and *R*. Repeated pairing of bell and meat simultaneously activates *B* and *M*; however, transmission from *M* to *S* remains the dominant driver of salivation during training, as repeated pairing strengthens transmission from *B* to *S*. Consequently, the bell alone eventually drives *S* above threshold, evoking salivation. As for *Stentor*, this ONN could be housed in the cytoplasm or in synapses and/or nuclei. Of course, such proof-of-principle models await experimental verification.

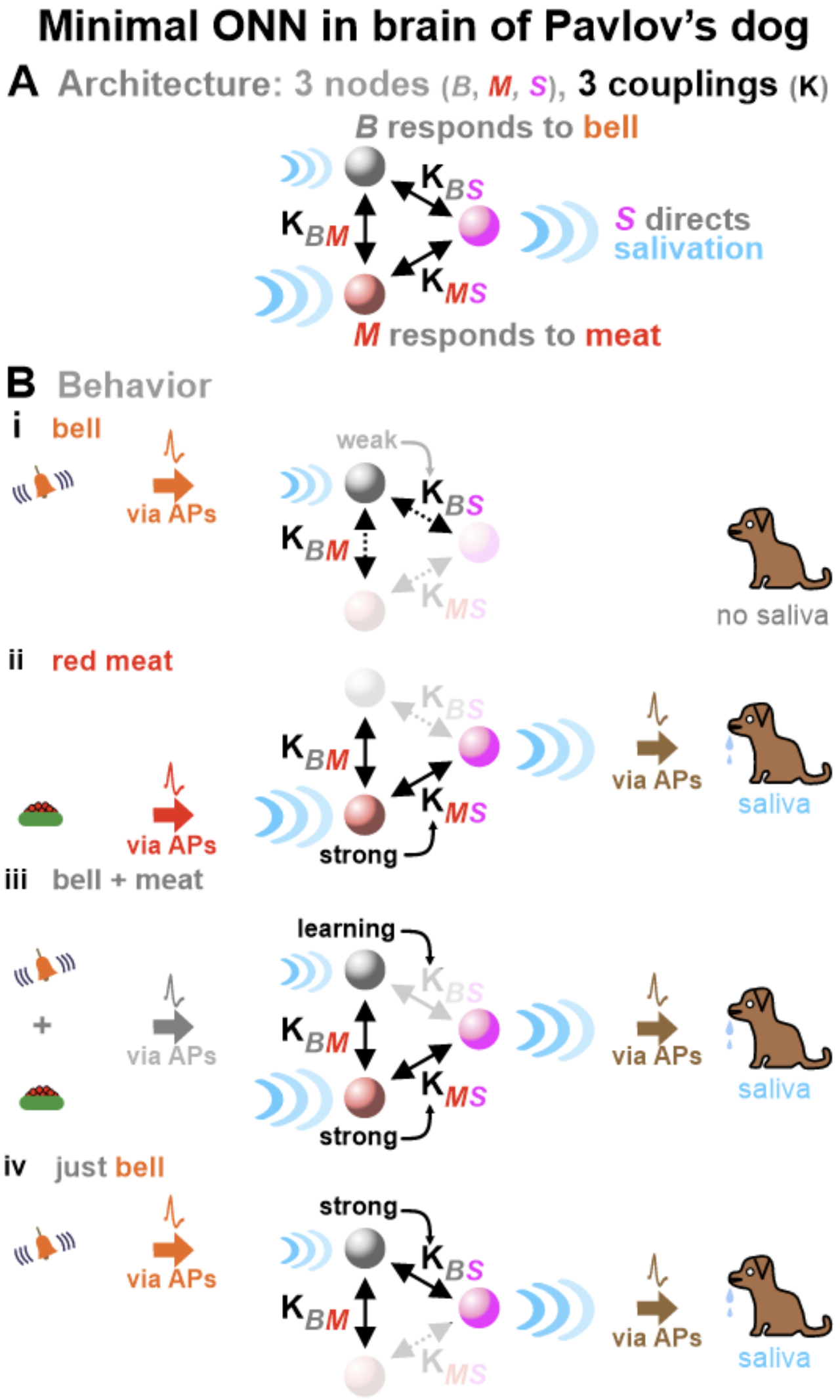

**Fig. S4. Minimal three-node ONN enabling the conditioned response of Pavlov’s dog (Fig. 4B).** Central panels are as Fig. S3, except nodes and pairwise couplings are relabeled, and each node now represents many other nodes in a pathway. (**A**) Architecture. Node *B* now senses $Ca^{2+}$ waves induced by the ringing bell, *M* by meat, and *S* controls salivation; couplings $K_{BS}$, $K_{MS}$, and $K_{BM}$ connect nodes. Couplings can be weak, strong, or absent depending on ONN state. (**B**) The ONN now receives waves from auditory/visual pathways that use action potentials (APs, left), and outputs waves that activate neuronal pathways triggering salivation (right). Dominant pathways are indicated (reduced transparency indicates inactive/weak ones). (**i**) A bell (before learning) generates a wave sensed by *B*; when it responds, ongoing signals are too weak to activate *S* (no salivation). (**ii**) Seeing meat activates *M* which generates signals driving *S* above the threshold triggering salivation. Information that *M* is active also reaches *B* through $K_{BM}$. (**iii**) Pairing stimuli (the learning phase) activates both *B* and *M;* however, $K_{M \rightarrow S}$ still drives salivation. Repeated pairing strengthens transmission from *L* to *R*, but $K_{HR}$ remains dominant in driving retraction. (**iv**) Ringing the bell after training activates *B*, and increased transmission from *B* to *S* drives *S* above the threshold.

I next illustrate how our 5,000-node nuclear bONN might deal with this question: ‘*what is your date of birth?*’ This again requires complex peripheral auditory/speech circuits and central neural nets, allied to data storage for decades. We begin with naïve pink clusters in a child’s brain cell (**Fig. S5A**). After repeatedly being told a date of birth, information is transferred (through spike trains and $Ca^{2+}$ waves) from auditory receptors to the center. Pink clusters now differentiate into stable red ones, and the original tengram becomes the engram storing the date (**Fig. S5B**). When asked the question later in life, the shape of the resulting wave is altered, and this triggers new spike trains that drive your answer (**Fig. S5C**).

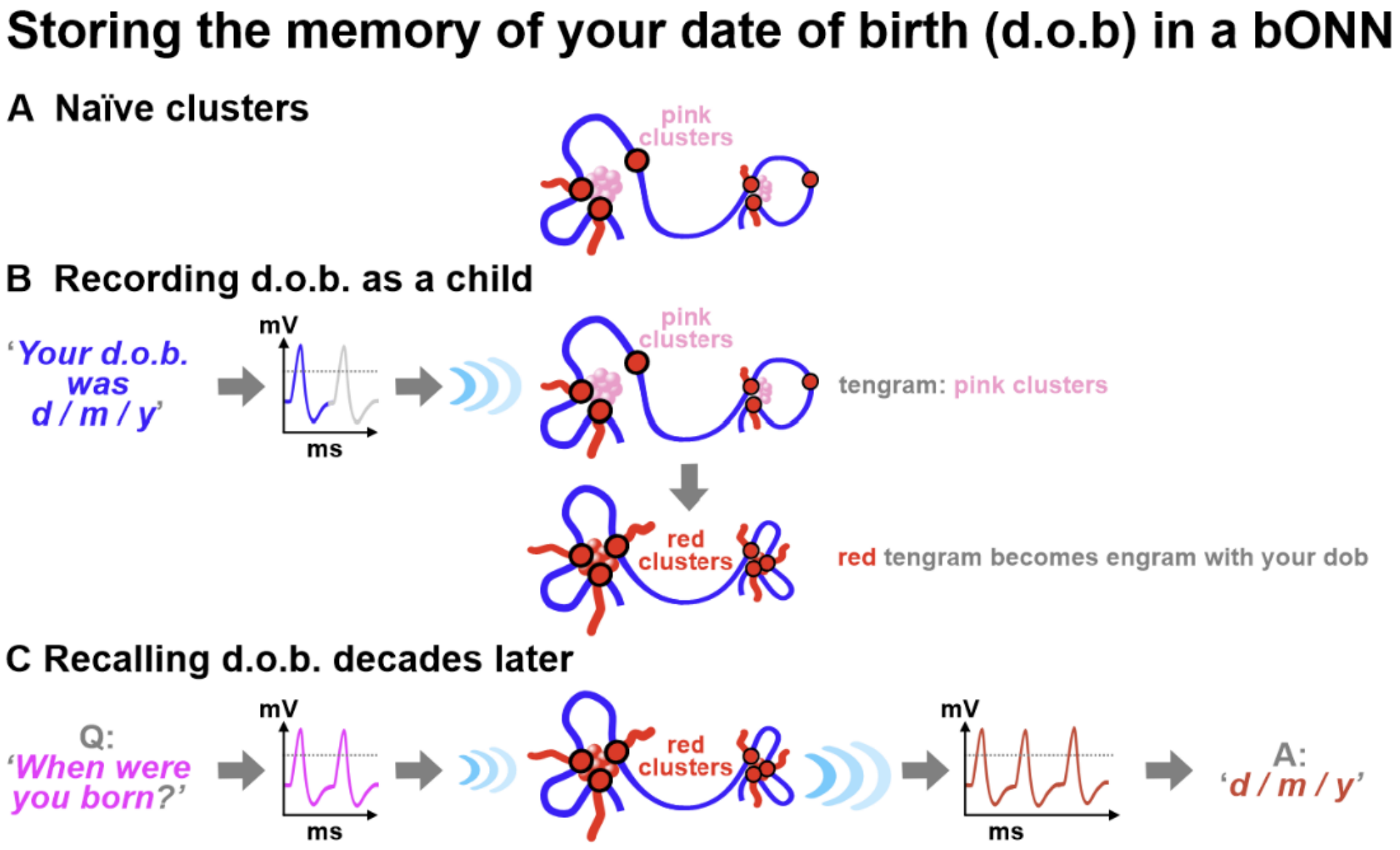

**Fig. S5. A minimal bONN enabling you to answer the question: ‘*when were you born?*’.** (**A**) Two pink clusters in the nucleus of this brain cell are part of a tengram specifying cell type. (**B**) As a child, you were repeatedly told your date of birth (d.o.b). Spike trains in auditory pathways ultimately generate $Ca^{2+}$ waves triggering transcriptional changes, transforming pink clusters into red ones that now stably encode the relevant information (tengrams → engrams). Experimental precedents for such a pathway include theta-burst stimulation of rat hippocampal slice cultures (3–12 Hz) to generate calcium oscillations in cell networks (17–33 mHz) that activate NFκB-dependent transcription resembling that observed after water-maze learning *in vivo* (*156*). CaMKIIα and calcineurin are also implicated in decoding spike-train frequencies into calcium-dependent signals (*157–159*). (**C**) You are asked decades later: *what is your date of birth*? A spike train in the speech circuit creates waves that are modified as they pass clusters, and these modified waves induce spike trains that trigger your answer.

### *Conclusions*

I conclude that clusters containing known reaction-diffusion proteins can signal in known ways to create a plausible nuclear bONN based on an existing infrastructure (i.e., transcription factories). This bONN’s operating regimes – node densities, oscillation frequencies, derived wave speeds plus diffusion constants – are quantitatively consistent with experimentally-observed $Ca^{2+}$ transport. Moreover, a simple 3-node bONN is able to reproduce the logic of Pavlovian conditioning (**Figs S3, S4**). In the context of the third type of information encoded by DNA in **Fig. 6**, I suggest evolution began with networks of clusters in the nuclei of single cells (as in **Fig. 2E**), endowed some (or all) of them with the $Ca^{2+}$ toolkit, discovered sweet-spot properties ($d/\lambda$ and $\Delta\phi$), and developed bONNs around them. Information in these bONNs is transmitted by diffusing $Ca^{2+}$ ions, either free or bound to calmodulin. Today, these bONNs in *Stentor* exploit sweet-spot properties during conditioning to store memories of encounters with predators and generate $Ca^{2+}$ waves driving cell retraction (**Fig. 4C**; **Fig. S3**). Later, when sodium-based neuronal signaling via action potentials evolved in animals (with faster inputs and outputs), additional systems and connectomes were built around these foundational ones. Today, we use all these systems when we remember and forget. I also speculate that some (perhaps all) of our enduring memories are stored as tengrams/engrams in these bONNs because the cell-fate system allied to oscillatory networks may provide unusually stable substrates for long-term information storage (*71*). Through this lens, bONNs are molecular counterparts of the reverberating assemblies proposed by D. O. Hebb, with oscillatory signaling maintaining memory traces after initiating stimuli disappear (*152*). In other words, transcription factories fire together, wire together, and compute together.